\documentclass[preprint,12pt]{elsarticle}

\usepackage[numbers]{natbib}
\usepackage{amsmath,amssymb,bm}
\usepackage{subfigure}
\usepackage{makecell}
\biboptions{sort&compress}
\usepackage[a4paper,total={6in, 8in}]{geometry}
\usepackage{atbegshi}% http://ctan.org/pkg/atbegshi
\AtBeginDocument{\AtBeginShipoutNext{\AtBeginShipoutDiscard}}

\begin{document}
%\let\WriteBookmarks\relax
%\def\floatpagepagefraction{1}
%\def\textpagefraction{.001}
%\shorttitle{Apparent long-range order in a generalized 2D XY model}
%\shortauthors{M. \v{Z}ukovi\v{c}}
%\begin{frontmatter}

\begin{frontmatter}

\title{Higher-order harmonics and apparent long-range order in a generalized two-dimensional XY model}                      
%\tnotemark[1,2]
%
%\tnotetext[1]{This document is the results of the research
   %project funded by the National Science Foundation.}
%
%\tnotetext[2]{The second title footnote which is a longer text matter
   %to fill through the whole text width and overflow into
   %another line in the footnotes area of the first page.}

\author{Milan \v{Z}ukovi\v{c}}
\ead{milan.zukovic@upjs.sk}
\address{Department of Theoretical Physics and Astrophysics, Institute of Physics, Faculty of Science, Pavol Jozef \v{S}af\'arik University in Ko\v{s}ice, Park Angelinum 9, 041 54 Ko\v{s}ice, Slovakia}

%\credit{Conceptualization, Investigation, Methodology, Software, Data curation, Visualization, Formal analysis, Validation, Writing - original draft, Writing - review \& editing, Resources, Project administration}

%\affiliation[1]{organization={Department of Theoretical Physics and Astrophysics, Institute of Physics, Faculty of Science, Pavol Jozef \v{S}af\'arik University in Ko\v{s}ice},
                %addressline={Park Angelinum 9}, 
                %city={Ko\v{s}ice},
%%               citysep={}, % Uncomment if no comma needed between city and postcode
                %postcode={04154}, 
%%                state={Kerala},
                %country={Slovakia}}

\maketitle

\begin{abstract}
We investigate a generalized two-dimensional XY model with a hierarchy of higher-order harmonic interactions preserving global continuous $O(2)$ symmetry. Monte Carlo simulations reveal a pronounced change of behavior as the number $n_t$ and order $q$ of the harmonics are increased. The low-temperature magnetization becomes essentially size independent over the range $L=12$--$96$ in a substantial region of $(n_t-q)$ parameter space, while the correlation length, susceptibility, and Binder-type observables develop pronounced structures that are consistent with a crossover from conventional quasi-long-range order toward an apparently ordered regime. The extremely large effective spin-wave stiffness makes the numerical problem increasingly difficult with Metropolis sampling becoming severely restricted on the simulated time scale. We therefore regard the present numerical evidence preliminarily as an apparent finite-size ordering and unresolved sampling effects rather than true LRO. The resolved data support a spin-wave interpretation of apparent finite-size order, while protocol dependence and numerical saturation prevent an equilibrium interpretation of the strongly constrained region. The infinite-harmonic limit is identified as a separate theoretical problem requiring an explicit limiting prescription.
\end{abstract}

%\begin{highlights}
%\item Higher harmonics produce apparent long-range order in a two-dimensional XY model
%\item Magnetization becomes nearly size independent over the simulated lattice sizes
%\item The observed crossover approximately follows contours of constant bare stiffness
%\item Angular Binder statistics reveal restricted sampling of magnetization directions
%\item Extreme stiffness challenges equilibration and the interpretation of ordering
%\end{highlights}

\begin{keyword}
Generalized XY model \sep Higher-order harmonics \sep Apparent long-range order \sep Finite-size effects \sep Spin-wave stiffness \sep Monte Carlo simulations
\end{keyword}

\end{frontmatter}

\section{Introduction}

The two-dimensional XY model is one of the canonical examples of a system in which continuous symmetry and thermal fluctuations prevent conventional spontaneous long-range order at finite temperature~\cite{merm66}. Instead, the model exhibits a Berezinskii--Kosterlitz--Thouless (BKT) transition between a high-temperature disordered phase and a low-temperature phase with quasi-long-range order (QLRO)~\cite{bere71,kost73}. In the latter phase, the spin correlation function decays algebraically and the magnetization vanishes in the thermodynamic limit. A recent review of BKT physics and departures from the standard scenario in two-dimensional systems is provided in Ref.~\cite{Ryzh26}.

An interesting question is how this scenario is modified when the interaction between neighboring planar spins contains several higher-order angular harmonics. Higher harmonics strongly penalize selected relative-angle fluctuations and may consequently produce a hierarchy of characteristic energy scales. Generalized XY models of this type have been studied in connection with nematic phases~\cite{lee85,kors85,carme87,carp89,hlub08,geng09,shi11,hubs13,qi13,nui18,zuko18,samlod24}, the change to first-order transition~\cite{doma84,himb84,ente02,ente05,sinh10a,sinh10b,zuko17,zuko25a}, multiple transitions in different universality classes, and the relation between continuous-spin models and discrete clock models~\cite{pode11,cano14,cano16,nui23,zuko24,zuko25b}.

Generalized XY models with higher harmonics are also motivated by experimentally observed deviations from sinusoidal phase coupling in superconducting devices. Higher Josephson harmonics have been identified in tunnel junctions~\cite{willsch2024}, while a substantial second-harmonic contribution has been reported in planar superconductor--semiconductor junctions~\cite{zhang2024}. Such current--phase relations correspond to Josephson energies containing terms of the form $-E_m\cos(m\Delta\theta)$, providing a physical basis for generalized XY interactions in phase descriptions of junction arrays when quantum fluctuations can be neglected. These developments motivate investigating how the harmonic content of an interaction modifies local angular confinement, collective stiffness, and ordering on experimentally accessible length scales while preserving global $\mathrm{U}(1)$ symmetry. The harmonic hierarchy considered here provides a systematic theoretical setting for exploring these questions, particularly the emergence of pronounced finite-size signatures of order and their relation to the asymptotic behavior of two-dimensional systems.

In the present work we consider a generalized XY model in which several harmonics of progressively increasing order are simultaneously present. We focus on the case in which the harmonic orders increase geometrically,
\begin{equation}
q_n=q^n,
\label{eq:qn}
\end{equation}
and the corresponding interaction strengths increase according to
\begin{equation}
J_n=\alpha^n,\quad \alpha>1.
\label{eq:Jn}
\end{equation}
The Hamiltonian is
\begin{equation}
{\mathcal H} =
-\sum_{\langle ij\rangle}
\sum_{n=0}^{n_t-1}
J_n
\cos\left[q_n(\theta_i-\theta_j)\right],
\label{eq:H}
\end{equation}
where $\theta_i\in[0,2\pi)$ and the sum extends over nearest-neighbor bonds of a square lattice.

For any finite $n_t$, Eq.~(\ref{eq:H}) remains invariant under the global transformation $\theta_i\rightarrow\theta_i+\Theta$, and therefore retains the continuous $O(2)$ symmetry of the standard XY model. Nevertheless, numerical simulations indicate that sufficiently strong higher-order interactions can produce remarkably strong suppression of angular fluctuations. In particular, for sufficiently large $q$ and $n_t$, the magnetization becomes nearly independent of system size over the accessible range of lattice sizes.

The present work is a direct extension of our recent study of the low-temperature magnetic properties of the same generalized planar-rotator model (Ref.~\cite{zuko26}). In that work, the analysis was restricted to relatively moderate values, $q\leq 5$ and $n_t\leq 5$, and showed that increasing either parameter strongly reinforces the low-temperature ferromagnetic correlations. In particular, the correlation-function exponent was found to decrease rapidly with increasing $q$ and $n_t$, while the spin-angle distribution became progressively narrower. For the largest parameters studied, $q=n_t=5$, the correlation function exhibited an apparent tendency toward saturation, closely mimicking true long-range order, although the finite low-temperature specific heat indicated consistency with harmonic fluctuations. The previous study therefore raised the question of whether the apparent QLRO-to-LRO crossover could become qualitatively different for still larger values of $q$ and $n_t$. The present work addresses this question by systematically extending the parameter range and examining the resulting finite-size behavior of the magnetization, susceptibility, correlation length, Binder quantities, and specific heat.

The purpose of the present paper is not to claim that these observations have already established spontaneous magnetization in the thermodynamic limit. Rather, we present the numerical phenomenology obtained so far, analyze the possible interpretations, and identify the numerical and theoretical questions that must be resolved before a definitive statement about the low-temperature phase can be made.

\section{Model and method}

We consider the Hamiltonian given by Eq.~(\ref{eq:H}), in which the number of harmonics is denoted by $n_t$, while the parameter $q$ determines the hierarchy of harmonic orders,
\begin{equation}
1,\ q,\ q^2,\ldots,q^{n_t-1}.
\label{eq:harmonic_sequence}
\end{equation}
The coupling constants are defined by Eq.~(\ref{eq:Jn}) and, unless stated otherwise, the results discussed below correspond to $\alpha=1.5$.

The conventional XY model is recovered for $n_t=1$, with $J_0=1$ and $q_0=1$. Increasing $n_t$ introduces progressively higher harmonics. Since both $q_n$ and $J_n$ increase with $n$, the highest harmonics can dominate the local curvature of the interaction at low temperature.

Expanding Eq.~(\ref{eq:H}) around a perfectly aligned state gives
\begin{equation}
\cos(q_n\Delta\theta)
\simeq
1-\frac{q_n^2}{2}(\Delta\theta)^2,
\label{eq:cos_expansion}
\end{equation}
where $\Delta\theta=\theta_i-\theta_j$. Consequently, for the parametrization of Eqs.~(\ref{eq:qn}) and (\ref{eq:Jn}), the bare harmonic stiffness is
\begin{equation}
\rho_0 = \sum_{n=0}^{n_t-1}J_n q_n^2 = \sum_{n=0}^{n_t-1}(\alpha q^2)^n = 
\frac{(\alpha q^2)^{n_t}-1}{\alpha q^2-1}.
\label{eq:rho0}
\end{equation}
%For the parametrization of Eqs.~(\ref{eq:qn}) and (\ref{eq:Jn}),
%\begin{equation}
%\rho_0 = \sum_{n=0}^{n_t-1}(\alpha q^2)^n
%\frac{(\alpha q^2)^{n_t}-1}{\alpha q^2-1}.
%\label{eq:rho0explicit}
%\end{equation}
Thus, $\rho_0$ grows extremely rapidly with both $q$ and $n_t$. This simple observation already indicates why the numerical behavior becomes qualitatively different from that of the conventional XY model.

We simulate square lattices of size $L \times L$, where $L=12,\ 24,\ 48,\ 72, \ 96$, with periodic boundary conditions using the Metropolis algorithm. Local Metropolis proposals take the form $\theta_i'=(\theta_i+\delta)\bmod 2\pi$, with $\delta$ drawn uniformly from $[-\Delta,\Delta]$. The production simulations used the proposal half-width $\Delta=\pi$. One Monte Carlo sweep consists of $N=L^2$ single-spin update attempts. Each run consists of $5 \times 10^6$ Monte Carlo sweeps (MCS) after discarding an initial interval of $10^6$ MCS. The mean values of the calculated observables are obtained from five independent runs.

For the parameter scans at $T=0.1$, each production run was initialized from a fully aligned configuration, with independent random-number streams used for different runs. For the temperature scans in Fig.~\ref{fig:x-T_q9_alp1_5}, we used a heating protocol: each sequence began from a fully aligned configuration at the lowest temperature, and the final configuration at each temperature served as the initial configuration at the next higher temperature.

\section{Numerical observables}

From the energy fluctuations we can compute the specific heat as
\begin{equation}
c=\frac{\langle {\mathcal H}^{2} \rangle - \langle {\mathcal H} \rangle^{2}}{NT^{2}},
\end{equation}
where $N=L^2$. Other quantities of interest are the magnetization per spin (magnetic order parameter)
\begin{equation}
m= \frac{\langle M \rangle}{N} =
\frac{1}{N} \left\langle
\left|
\sum_j e^{i\theta_j}
\right| \right\rangle
\label{eq:magnetization}
\end{equation}
and the magnetic susceptibility, defined from magnetization-magnitude fluctuations as
\begin{equation}
\label{chi}\chi = \frac{\langle M^{2} \rangle - \langle M \rangle^{2}}{NT}.
\end{equation}

The next important quantity is the second-moment correlation length, calculated from the magnetic structure factor as
\begin{equation}
\xi_L=
\frac{1}{2\sin(\pi/L)}
\left[
\frac{S(\mathbf{0})}{S_{\mathrm{used}}(\mathbf{k}_x)}
-1
\right]^{1/2},
\label{eq:correlation_length}
\end{equation}
where
\begin{equation}
\mathbf{k}_x=(2\pi/L,0).
\end{equation}
and
\begin{equation}
S(\mathbf{k})=
\frac{1}{N}
\left\langle
\left|\sum_{j=1}^{N}
e^{i\theta_j}e^{i\mathbf{k}\cdot\mathbf{r}_j}
\right|^2
\right\rangle.
\end{equation}
Here, $S_{\mathrm{used}}(\mathbf{k}_x)$ includes the
configuration-level intensity floor defined in Eq.~(\ref{eq:S_used}).
The implementation evaluates the complex-spin Fourier intensity
at zero momentum and at a single smallest nonzero wavevector,
$\mathbf{k}_x=(2\pi/L,0)$, where $x$ denotes the lattice-row
coordinate. No averaging over the two lattice directions or
opposite wavevectors is performed. For a reflection-symmetric equilibrium ensemble, the complex-spin
structure factor agrees with the vector-spin definition after
ensemble averaging. Using a single wavevector provides less
symmetry averaging, however, and finite-run estimates can differ
when sampling is incomplete.

Its finite-size ratio $\xi_L/L$ is particularly useful for distinguishing a short-range correlated phase from a regime in which the correlation length exceeds the simulated system size.

For two system sizes $L_1$ and $L_2$, we define an effective magnetic exponent by
\begin{equation}
\eta_{\rm eff}(L_1,L_2)
=
-\frac{2\ln[m(L_2)/m(L_1)]}
{\ln(L_2/L_1)}.
\label{eq:etaeff}
\end{equation}
If the magnetization scales as
\begin{equation}
m(L)\sim L^{-\eta/2},
\label{eq:m_scaling}
\end{equation}
then $\eta_{\rm eff}$ approaches the anomalous exponent $\eta$ for sufficiently large systems. In contrast, a size-independent magnetization produces $\eta_{\rm eff}\simeq0$.

We also consider the Binder cumulant and an angular Binder-type quantity in order to distinguish changes in the magnitude and angular distribution of the order parameter. The magnetic Binder cumulant is defined as
\begin{equation}
U_4 =
1-\frac{\left\langle M^4\right\rangle}
{2\left\langle M^2\right\rangle^2},
\label{eq:binder_magnetic}
\end{equation}
and for a two-component magnetic order parameter, the limiting values are $U_4 \rightarrow 0$ for a disordered phase, and $U_4 \rightarrow \frac{1}{2}$ for a perfectly ordered phase.

In a quasi-long-range-ordered phase, $U_4$ generally remains size dependent and approaches an intermediate value rather than exhibiting the simple limiting behavior of a conventional long-range-ordered phase. In a true long-range-ordered phase, $U_4$ is expected to approach $1/2$ in the thermodynamic limit. However, a value of $U_4$ close to $1/2$ does not by itself constitute evidence for true long-range order. An insufficiently equilibrated or frozen ferromagnetic configuration can also yield $U_4\simeq 1/2$.

The angular Binder ratio is defined from the magnetization angle as
\begin{equation}
U_A =
1-\frac{\left\langle A_q^4\right\rangle}
{3\left\langle A_q^2\right\rangle^2},
\label{eq:binder_angular}
\end{equation}
where $A_q = \cos(q\phi_M)$ and $\phi_{M} = \arg(\sum_j e^{i\theta_j})$.

%The complex generalized magnetization is calculated as
%\begin{equation}
%M =
%\frac{1}{N}\sum_{j=1}^{N}
%\exp\left(i q_h\theta_j\right),
%\label{eq:generalized_magnetization}
%\end{equation}
%so that
%\begin{equation}
%\phi_M = \arg\left[
%\frac{1}{N}\sum_{j=1}^{N}
%\exp\left(i q_h\theta_j\right)
%\right].
%\end{equation}

%The quantity $A$ measures the angular component of the magnetization. The corresponding Binder ratio is constructed using the fourth and second moments of $A_q$.

For a uniformly distributed magnetization angle, $\langle A_q^2\rangle=1/2$ and $\langle A_q^4\rangle=3/8$, resulting in $U_A=1/2$. Its approach to $2/3$ would indicate a suppression of the relative fluctuations of $A_q^2$, as follows from the identity $U_A=2/3-\operatorname{Var}(A_q^2)/[3\langle A_q^2\rangle^2]$. Consequently, the finite-size behavior of $U_A$ can be used to identify changes in the angular fluctuations and restricted angular sampling. Thus, $U_A$ is a diagnostic of angular localization/locking, not by itself a proof of an emergent discrete symmetry or true LRO.

To quantify the thermal renormalization of the bare stiffness
$\rho_0$ defined in Sec.~2, we additionally measure the total
helicity modulus, which characterizes the free-energy response
to a uniform twist of the physical spin angles.

Introducing a phase increment $a$ on
each bond in the $x$ direction,
$\theta_i-\theta_j\rightarrow\theta_i-\theta_j-a$, we define
\begin{equation}
\Upsilon_x =
\left.\frac{1}{N}\frac{\partial^2 F(a)}{\partial a^2}
\right|_{a=0}
=
\frac{\langle K_x\rangle}{N}
-\frac{1}{NT}
\left(\langle I_x^2\rangle-\langle I_x\rangle^2\right),
\label{eq:helicity_total}
\end{equation}
where $N=L^2$, $q_n=q^n$ as defined in Eq.~(\ref{eq:qn}), and
\begin{align}
K_x &=
\sum_{\langle ij\rangle_x}
\sum_{n=0}^{n_t-1}
J_n q_n^2
\cos\!\left[q_n(\theta_i-\theta_j)\right],\\
I_x &=
\sum_{n=0}^{n_t-1} I_{x,n},
\qquad
I_{x,n} =
J_n q_n
\sum_{\langle ij\rangle_x}
\sin\!\left[q_n(\theta_i-\theta_j)\right].
\end{align}
Each bond in the positive $x$ direction is counted once.
The current fluctuation term includes correlations between
different harmonics:
\begin{equation}
\operatorname{Var}(I_x)
=
\sum_n \operatorname{Var}(I_{x,n})
+
2\sum_{n<m}
\operatorname{Cov}(I_{x,n},I_{x,m}).
\end{equation}
Consequently, the total helicity modulus cannot in general
be obtained by summing estimators containing only the
individual harmonic current variances.
We report $\Upsilon_x/\rho_0$, where
$\rho_0=\sum_{n=0}^{n_t-1}J_n q_n^2$ is the bare stiffness,
and compare the effective magnetization exponent with
the stiffness-based prediction
$\eta_{\Upsilon}(L)=T/[2\pi\Upsilon_x(L)]$. To simplify notation in the following we use $\Upsilon \equiv \Upsilon_x$. 

\section{Results}

We focus on low temperatures, where the effects of the higher harmonics are particularly pronounced and an apparent long-range order behavior appears. Most of the results below are presented in the $(n_t,q)$ parameter plane for $T=0.1$ and the values represent averages obtained from five independent MC runs.

\subsection{Response functions}

\begin{figure}[t]
\centering
\subfigure{\includegraphics[scale=0.55,clip]{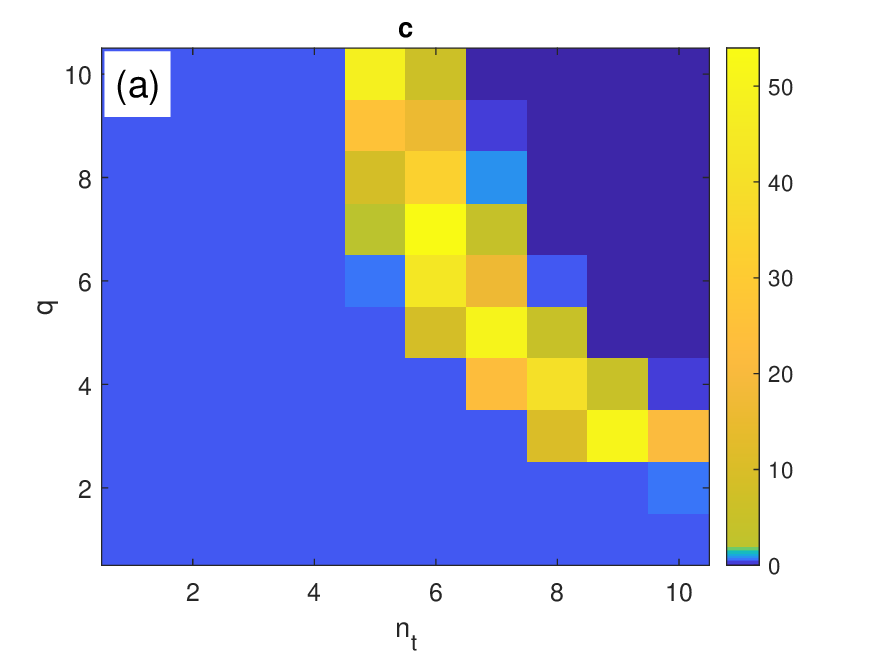}\label{fig:c-nt-q_T01_alp1_5_L96}}\hspace*{-5mm}
\subfigure{\includegraphics[scale=0.55,clip]{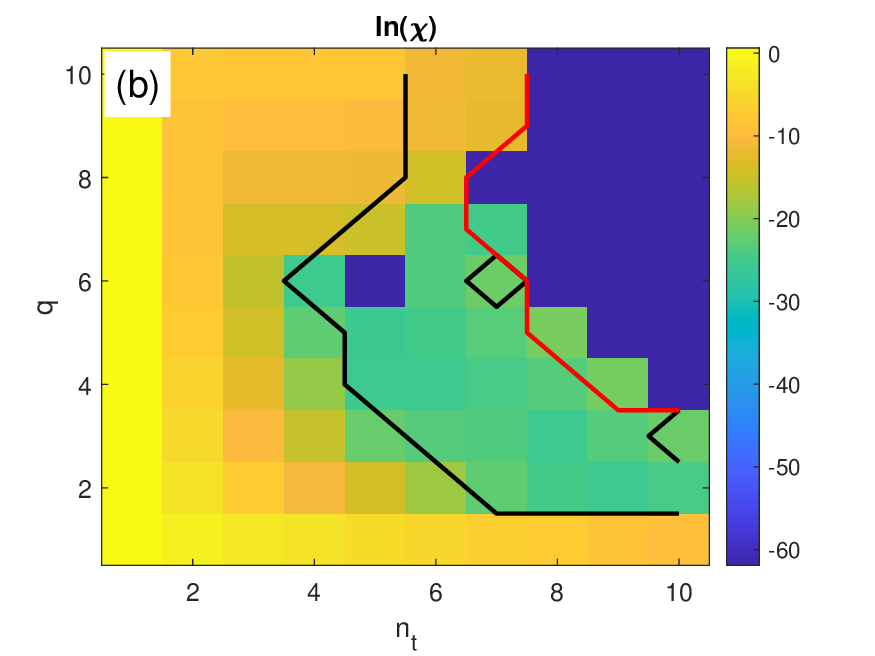}\label{fig:log_chi-nt-q_T01_alp1_5_L96}}
\caption{The parameter dependence of the low-temperature response functions. The maps show (a) the specific heat and (b) magnetic susceptibility (presented on logarithmic scale) as functions of $q$ and $n_t$ at $T=0.1$ for $L=96$. In (b) the black line delineates parameter points at which at least one of the five independent runs yields a susceptibility classified as numerically unresolved by the approximate floating-point screening criterion. The line is obtained by contouring the corresponding binary mask at level $0.5$. Points outside the marked region are not thereby guaranteed to be free of numerical or sampling errors. The red line marks the subset of the points for which all five runs are flagged as numerically unresolved.}
\label{fig:resp_maps}
\end{figure}

The specific heat in Fig.~\ref{fig:c-nt-q_T01_alp1_5_L96} exhibits a pronounced ridge separating two low-temperature regimes. For smaller values of $q$ and $n_t$, $c$ remains close to the harmonic value $c\simeq 1/2$, as expected for the conventional low-temperature spin-wave regime. Upon crossing the ridge toward larger $q$ and $n_t$, however, the specific heat becomes strongly suppressed and eventually approaches values close to zero.

This suppression is qualitatively different from the conventional harmonic behavior and coincides approximately with the region in which the magnetization becomes nearly size independent, the effective exponent becomes extremely small, and the lowest nonzero momentum components of the structure factor are strongly suppressed. The same tendency is visible in the temperature dependencies of Fig.~\ref{fig:x-T_q9_alp1_5}, where increasing $n_t$ produces a strongly suppressed low-temperature specific heat.

At present, the origin of this behavior should be interpreted with caution. For any finite set of smooth harmonic interactions, ordinary small-amplitude spin-wave fluctuations would normally give a finite harmonic contribution to the specific heat. Consequently, increasing stiffness alone does not explain the observed suppression toward $c \simeq 0$. The present sampling and numerical-precision limitations prevent its assignment to an equilibrium mechanism. Its relation to the equilibration problem is discussed in Sec.~\ref{MC_problem}.

\begin{figure}[t]
\centering
\includegraphics[scale=0.55,clip]{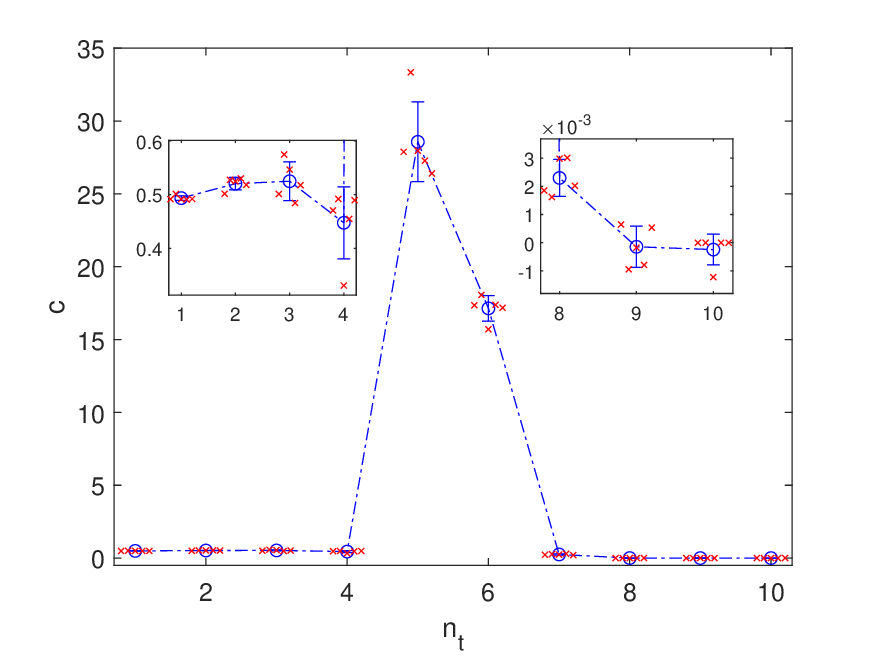}
\caption{Specific heat per spin along the $q=9$ cut of the
parameter map at $L=96$, $T=0.1$, and $\alpha=1.5$.
Red crosses show estimates from five independent ordered-start
production runs and are displaced by fixed horizontal offsets
around each integer $n_t$ for visibility. Blue circles show
their arithmetic mean, and error bars denote plus or minus
one sample standard deviation across the five estimates.
Each run comprises $10^6$ discarded sweeps followed by
$5\times10^6$ measurement sweeps.
Insets magnify the regions $n_t=1$--$4$ and $n_t=8$--$10$.
The dash-dotted line is a guide to the eye.}
\label{fig:c_run_scatter}
\end{figure}

To quantify the reproducibility of the specific-heat ridge, Fig.~\ref{fig:c_run_scatter} shows a cut at $q=9$ through the parameter map, together with the estimates obtained from the five independent ordered-start production runs. The large maximum at $n_t=5$ is present in all five runs and is therefore not attributable to a single exceptional realization. Appreciable run-to-run scatter is nevertheless visible near the ridge. The insets resolve the smaller variations in the approximately harmonic regime and the very small estimates at large $n_t$. The error bars represent one standard deviation of the individual run estimates, rather than the standard error of their mean. They quantify reproducibility under the production protocol and do not account for a systematic sampling bias common to runs initialized from the aligned state. At the largest $n_t$, some individual estimates become slightly negative. Since the exact energy variance is nonnegative, these values indicate numerical limitations in its evaluation and are not interpreted as physical negative specific heats.

The susceptibility provides a complementary indication of the same change. Its suppression by many orders of magnitude in the large-$q$, large-$n_t$ region reflects the extremely small fluctuations of the magnetization magnitude. Importantly, the boundary visible in $\chi$ approximately follows that observed in $c$, despite the two quantities probing different fluctuations. The correspondence between these independently calculated observables suggests that the structure in the $(n_t,q)$ plane is not specific to a single diagnostic.

We note that the susceptibility is obtained from the difference of two
magnetization moments and is therefore susceptible to numerical
cancellation when the magnetization fluctuations become extremely
small. Although the two moments were not retained separately,
the stored susceptibility provides the implied variance
$v_m=T\chi/N$, which can be compared with the approximate
double-precision scale
$\epsilon_{\mathrm{mach}}\langle m\rangle^2$.
Estimates at or below this scale are classified as numerically
unresolved rather than interpreted as evidence of vanishing
equilibrium fluctuations. This criterion provides an approximate
numerical screening and does not establish the reliability or
equilibration of the remaining estimates.

\subsection{Magnetization, effective exponent and correlation length}

The simultaneous behavior of $m$, $\eta_{\rm eff}$, and $\xi_L/L$ provides the most direct evidence for the development of an apparently ordered regime. These quantities probe different
aspects of the same phenomenon. The magnetization measures the overall degree of alignment, $\eta_{\rm eff}$ directly quantifies its finite-size decay, while $\xi_L/L$ measures the spatial extent
of the magnetic correlations relative to the system size.

\begin{figure}[t]
\centering
\subfigure{\includegraphics[scale=0.55,clip]{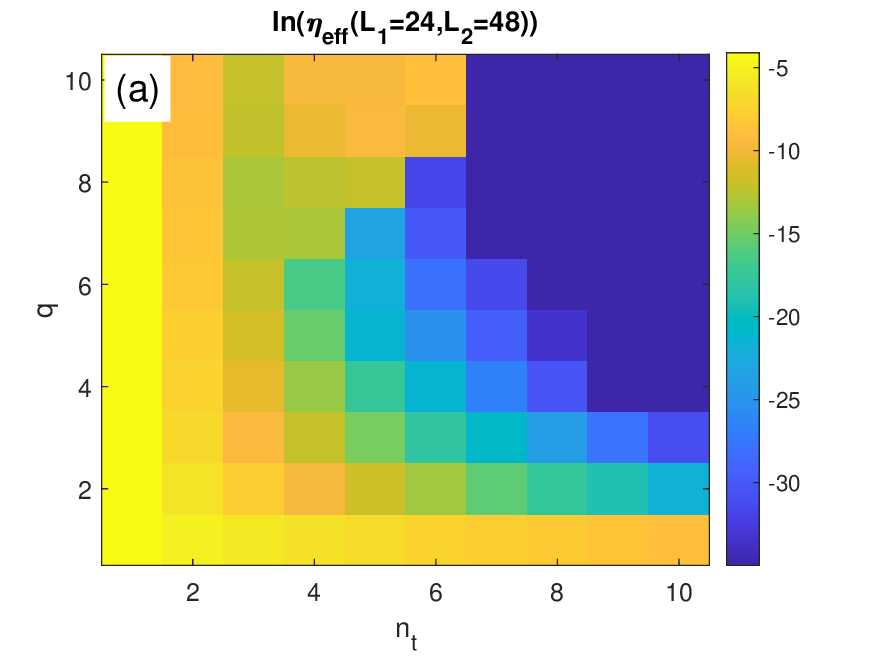}\label{fig:log_eta-nt-q_T01_alp1_5_L24_48}}\hspace*{-5mm}
\subfigure{\includegraphics[scale=0.55,clip]{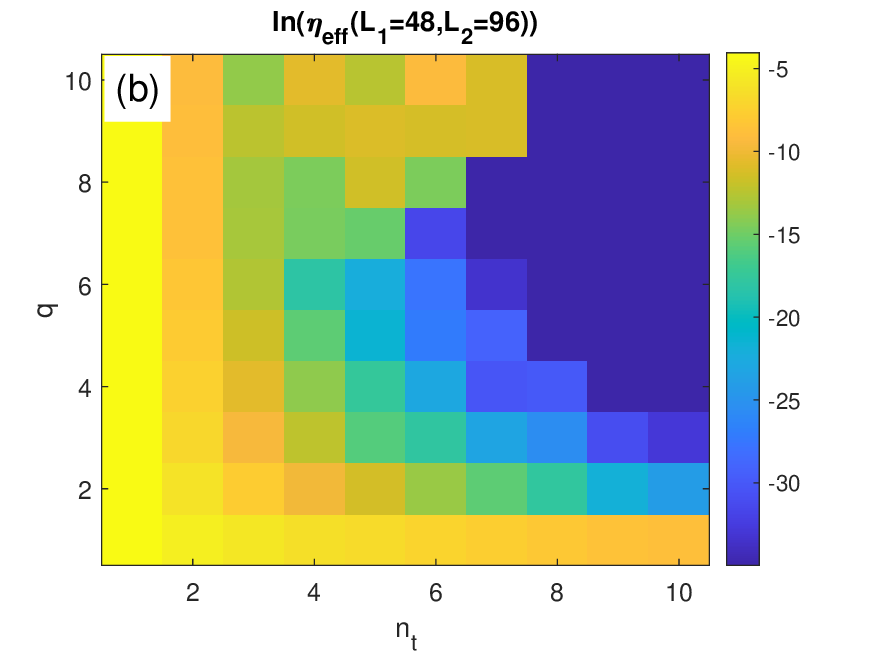}\label{fig:log_eta-nt-q_T01_alp1_5_L48_96}}
\caption{The maps of the effective exponent $\eta_{\rm eff}$ for (a) $L_1=24$, $L_2=48$ and (b) $L_1=48$, $L_2=96$ (presented on logarithmic scale) as functions of $q$ and $n_t$ at $T=0.1$. Nonpositive estimates are assigned a positive plotting floor $6.4\times10^{-16}$ for the logarithmic display; this replacement does not enter the statistical-resolution criterion. The red lines delineate parameter points at which the magnetization difference between the two lattice sizes does not exceed one combined standard error,
$|\bar m(L_1)-\bar m(L_2)| \leq [\mathrm{SE}_{m(L_1)}^2+ \mathrm{SE}_{m(L_2)}^2]^{1/2}$. At these points, $\eta_{\mathrm{eff}}$ is classified as statistically unresolved.}
\label{fig:eta_eff_maps}
\end{figure}

The maps of $\eta_{\rm eff}$ in Fig.~\ref{fig:eta_eff_maps} show a remarkably sharp separation between a region with a small but clearly resolvable effective exponent and a region in which $\eta_{\rm eff}$ becomes statistically unresolved under the criterion in Fig.~\ref{fig:eta_eff_maps}. The boundary has a shape similar to that observed in the response functions. In particular, increasing $q$ systematically shifts the onset of the near-zero $\eta_{\rm eff}$ regime toward smaller $n_t$. This again indicates that the relevant control parameter is not either $q$ or $n_t$ separately, but the combined increase of the harmonic hierarchy and its associated stiffness.

The contour in Fig.~\ref{fig:eta_eff_maps} identifies effective exponents that are statistically unresolved according to the combined-standard-error criterion stated in the caption. This criterion is distinct from the floating-point screening applied to the susceptibility. An unflagged exponent is not thereby guaranteed to be free of numerical cancellation or sampling bias shared by the runs.

\begin{figure}[t]
\centering
\includegraphics[scale=0.55,clip]{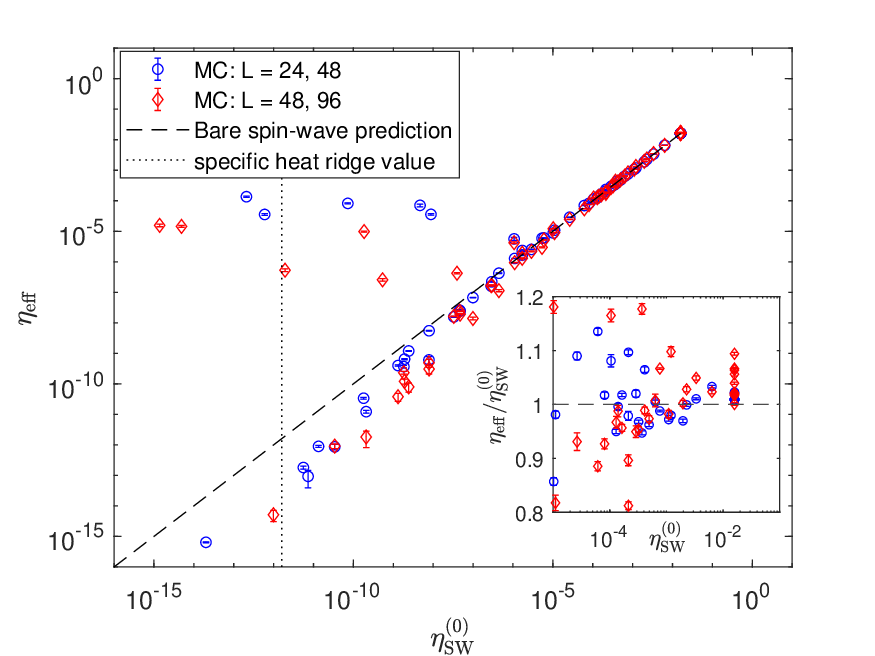}
\caption{Effective magnetic exponent $\eta_{\rm eff}$ obtained from the
size dependence of the magnetization at $T=0.1$ and $\alpha=1.5$, plotted
against the bare spin-wave prediction
$\eta_{\rm SW}^{(0)}=T/(2\pi\rho_0)$. Each symbol represents one
$(q,n_t)$ pair; circles and diamonds denote the lattice-size pairs
$(24,48)$ and $(48,96)$, respectively. The dashed line denotes equality. The vertical dotted line corresponds to the specific-heat ridge discussed in Sec. 4.4.
The inset shows $\eta_{\rm eff}/\eta_{\rm SW}^{(0)}$ for
$\eta_{\rm SW}^{(0)}\geq 10^{-5}$; the horizontal dashed line denotes
unity. Error bars represent one standard error propagated from the
magnetization estimates for five independent runs at each size.}
\label{fig:eta_sw}
\end{figure}

To test whether the small effective exponents seen in the parameter maps
are consistent with conventional spin-wave behavior, we compare
$\eta_{\rm eff}$ with the bare prediction
$\eta_{\rm SW}^{(0)}=T/(2\pi\rho_0)$, where
$\rho_0=\sum_{n=0}^{n_t-1}J_n q^{2n}$ is the curvature of the bond
potential at its ferromagnetic minimum. For both lattice-size pairs,
$\eta_{\rm eff}$ follows the decrease of $\eta_{\rm SW}^{(0)}$ over
more than three decades. For the points displayed in the inset of
Fig.~\ref{fig:eta_sw}, the ratio
$\eta_{\rm eff}/\eta_{\rm SW}^{(0)}$ ranges from approximately $0.81$
to $1.18$. Thus, the bare stiffness accounts for the magnitude and
parameter dependence of the measured exponent to within about $20\%$
over this range, although several deviations from unity exceed the
statistical error bars.

At larger stiffnesses, the estimates from the two lattice-size pairs
show appreciable scatter both above and below the bare prediction.
To put this regime in perspective, the specific-heat ridge discussed
in Sec.~4.4 lies near $\ln\rho_0\simeq 23$, for which
$\eta_{\rm SW}^{(0)}\simeq 1.6\times10^{-12}$ at $T=0.1$. Since
$m(L)\propto L^{-\eta/2}$, the predicted relative decrease in
magnetization upon doubling $L$ is then only
$1-2^{-\eta_{\rm SW}^{(0)}/2}\simeq 5.7\times10^{-13}$.
Conventional spin-wave theory therefore provides a quantitative
explanation for why the magnetization can appear size independent
on the simulated lattices. The simulations do not resolve the
predicted exponent at the ridge, however, and the spin-wave estimate
alone does not explain the specific-heat anomaly.

\begin{figure}[t]
\centering
\subfigure{\includegraphics[scale=0.55,clip]{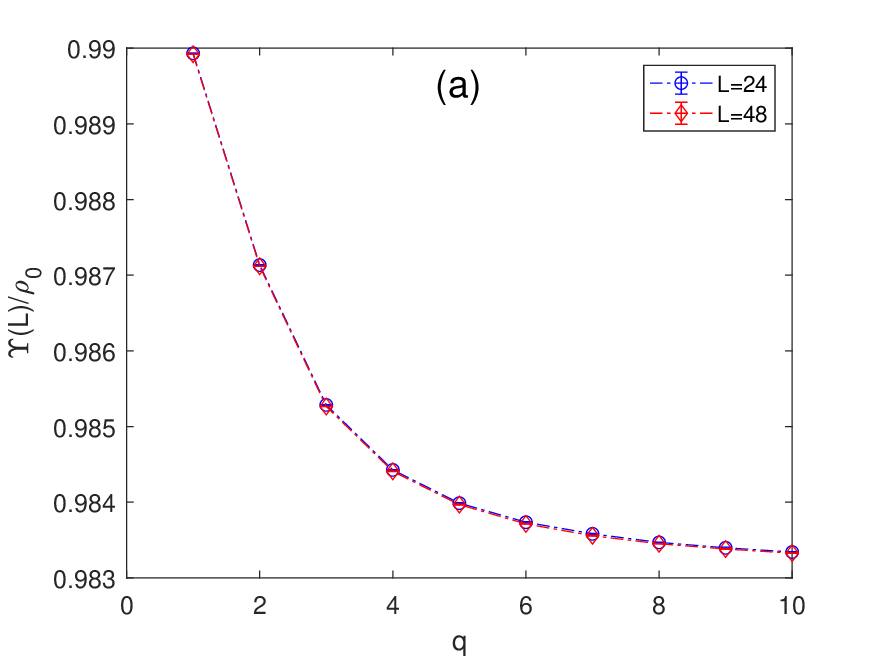}\label{fig:y_norm}}\hspace*{-5mm}
\subfigure{\includegraphics[scale=0.55,clip]{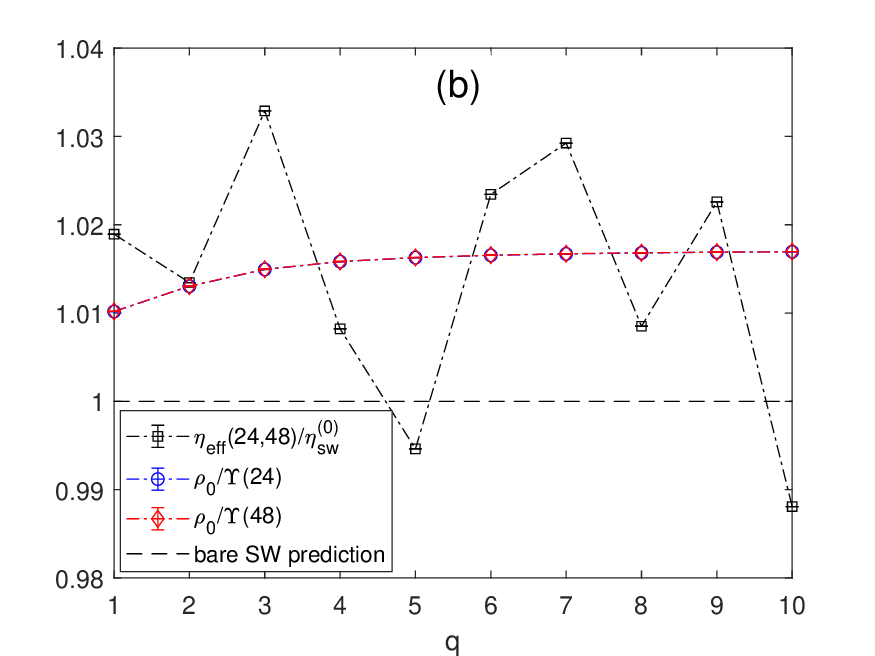}\label{fig:eta}}
\caption{
(a) Total helicity modulus normalized by the bare stiffness
$\rho_0=1+\alpha q^2$ for $L=24$ and $48$.
(b) Effective magnetization exponent
$\eta_{\mathrm{eff}}(24,48)$ divided by
$\eta_{\mathrm{SW}}^{(0)}=T/(2\pi\rho_0)$, compared with
the helicity-based ratios $\rho_0/\Upsilon(L)$.
Results are shown for $n_t=2$, $\alpha=1.5$, and $T=0.1$.
Error bars represent one standard error estimated from
five independent runs, with propagation for derived quantities;
some are smaller than the symbols. Lines connecting symbols are guides to the eye. The horizontal broken line at unity in panel (b) represents the bare spin-wave prediction.}
\label{fig:helicity}
\end{figure}

To assess the effect of stiffness renormalization, we measured
the total helicity modulus for $n_t=2$, $q=1,\ldots,10$,
$\alpha=1.5$, and $T=0.1$, using five independent runs
for each of the sizes $L=24$ and $48$.
As shown in Fig.~\ref{fig:helicity}(a), the normalized modulus
$\Upsilon/\rho_0$ decreases from approximately $0.990$ at
$q=1$ to $0.983$ at $q=10$, with little visible size dependence.
The corresponding helicity-based exponent therefore exceeds
the bare spin-wave prediction by only about $1.0$--$1.7\%$.
Figure~\ref{fig:helicity}(b) compares these predictions with
$\eta_{\mathrm{eff}}(24,48)$ obtained from the magnetization.
The ratio $\eta_{\mathrm{eff}}/\eta_{\mathrm{SW}}^{(0)}$
ranges approximately from $0.988$ to $1.033$, demonstrating
agreement with the bare prediction at the few-percent level.
Replacing the bare stiffness by the measured helicity modulus
does not systematically eliminate the residual discrepancies,
several of which exceed the estimated statistical uncertainties.
These results support the quantitative relevance of the
spin-wave description for this two-harmonic scan, while leaving
finite-size corrections and residual sampling effects as
possible sources of the remaining differences.
They do not establish equilibration in the larger-$n_t$
region where the sampling diagnostics reveal pronounced
limitations.

\begin{figure}[t]
\centering
\subfigure{\includegraphics[scale=0.55,clip]{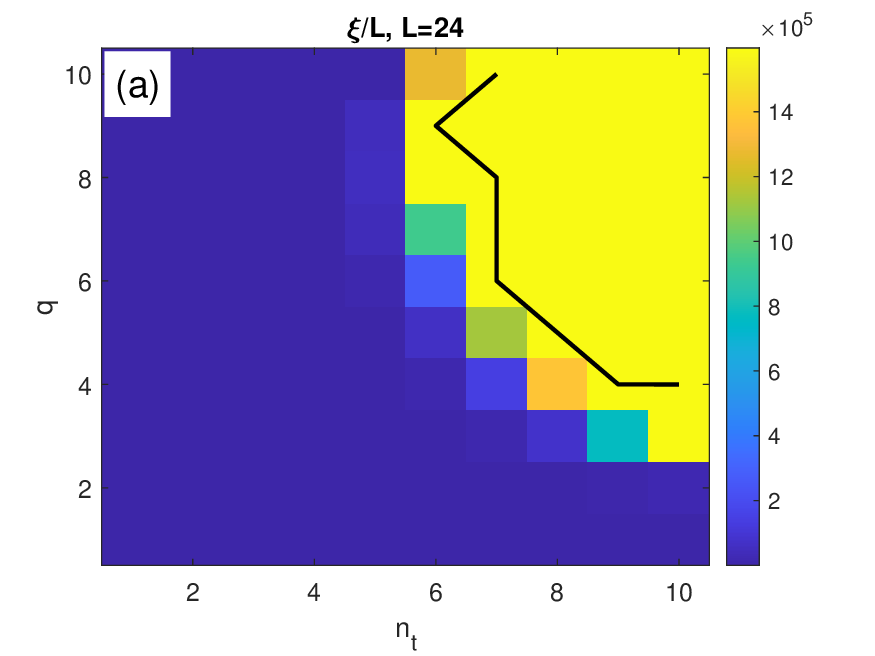}\label{fig:xi-nt-q_T01_alp1_5_L24}}\hspace*{-5mm}
\subfigure{\includegraphics[scale=0.55,clip]{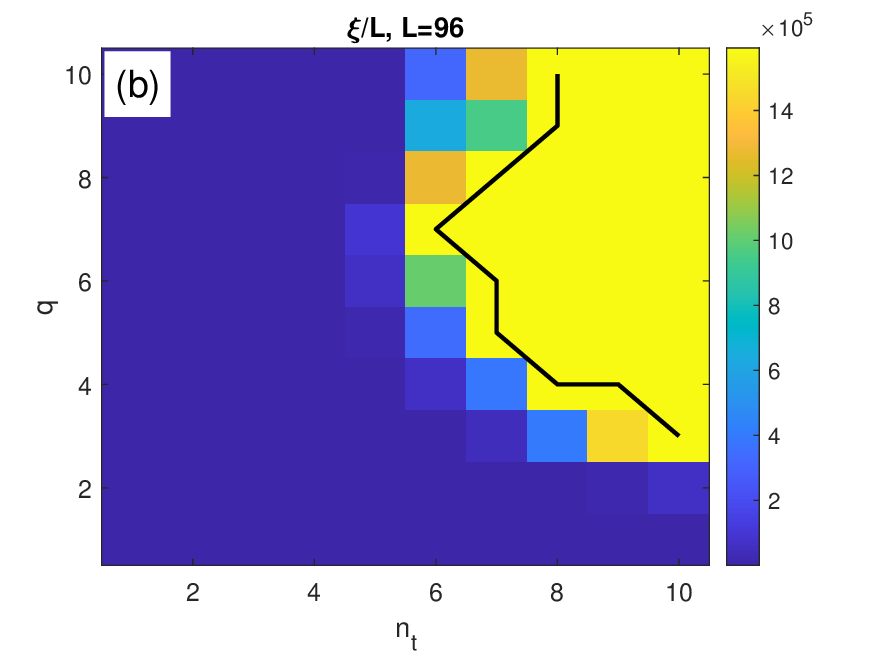}\label{fig:xi-nt-q_T01_alp1_5_L96}}\hspace*{-5mm}\\
\subfigure{\includegraphics[scale=0.55,clip]{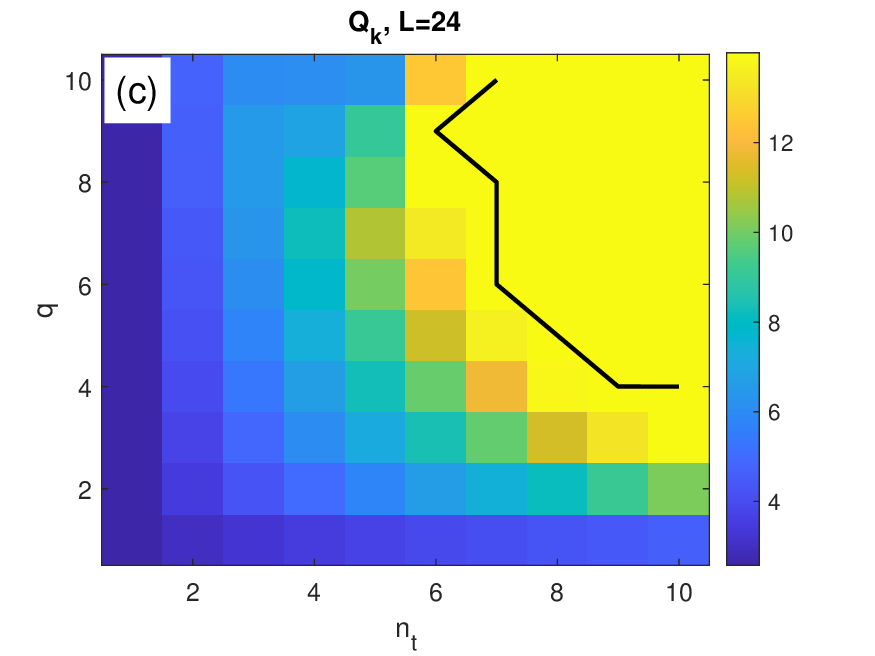}\label{fig:qk-nt-q_T01_alp1_5_L24}}\hspace*{-5mm}
\subfigure{\includegraphics[scale=0.55,clip]{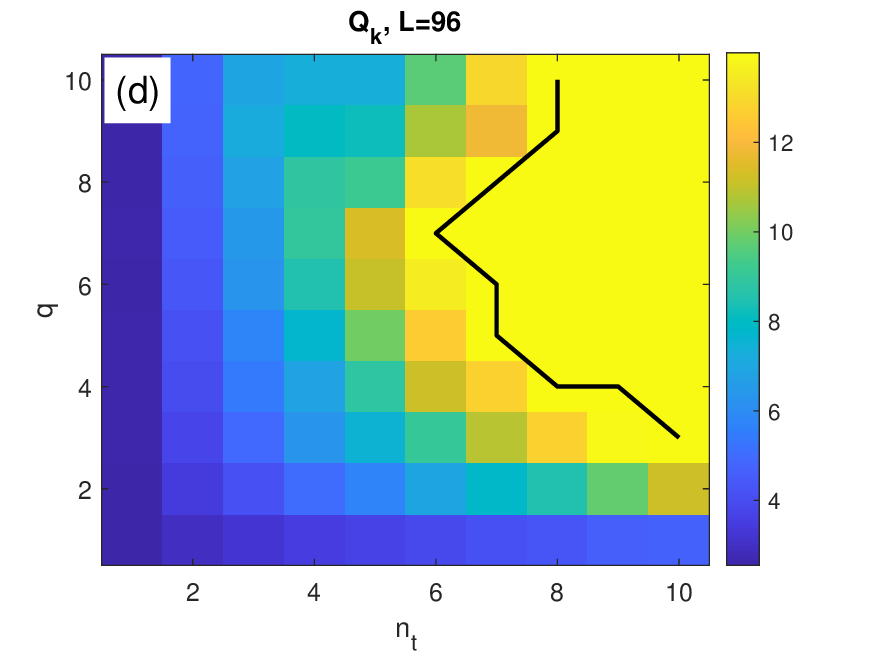}\label{fig:qk-nt-q_T01_alp1_5_L96}}
\caption{Maps of the correlation-length ratio $\xi_L/L$
for (a) $L=24$ and (b) $L=96$, and of $Q_k=-\log_{10} \left[ \frac{S_{\mathrm{used}}(\mathbf{k}_x)} {S(\mathbf{0})}\right]$
for (c) $L=24$ and (d) $L=96$, as functions of $q$ and $n_t$ at $T=0.1$ and $\alpha=1.5$.
Displayed values are averages over five independent runs.
For $Q_k$, the transformation from the stored $\xi_L$ was
performed separately for each run before averaging.
The black lines show the contour
$\overline{Q_k}=14-10^{-6}$, identifying near-saturation of the
five-run average. The same contour is overlaid on the
corresponding $\xi_L/L$ map. The numerical cutoff is a lower
bound of $10^{-14}$ imposed on the instantaneous normalized
nonzero-momentum Fourier intensities before averaging.
Values outside the near-saturated region are not necessarily
free from cutoff effects.}
\label{fig:cor_length_maps}
\end{figure}

The second-moment correlation-length estimator provides a
complementary measure of the suppression of long-wavelength
magnetic fluctuations. As shown in Fig.~\ref{fig:cor_length_maps}(a,b), $\xi_L/L$
increases by several orders of magnitude with increasing $q$
and $n_t$ at both lattice sizes. Its interpretation follows
from
\begin{equation}
\frac{\xi_L}{L}
=
\frac{1}{2L\sin(\pi/L)}
\left[
\frac{S(\mathbf{0})}{S_{\mathrm{used}}(\mathbf{k}_x)}
-1
\right]^{1/2}.
\end{equation}
where
\begin{equation}
S_{\mathrm{used}}(\mathbf{k}_x)
=
N\left\langle
\max\!\left(I_{\mathbf{k}_x},10^{-14}\right)
\right\rangle,
\qquad
I_{\mathbf{k}_x}
=
\left|
\frac{1}{N}\sum_{j=1}^{N}
e^{i\theta_j}e^{i\mathbf{k}_x\cdot\mathbf{r}_j}
\right|^2,
\quad
\mathbf{k}_x=(2\pi/L,0).
\label{eq:S_used}
\end{equation}
Here, the nonzero-momentum structure factor is evaluated at a
single wavevector, with the numerical floor applied to each
instantaneous normalized Fourier intensity before averaging.
Without the imposed floor, the ratio $\xi_L/L$ is not bounded by unity
and becomes arbitrarily large as the nonzero-momentum weight
vanishes relative to $S(\mathbf{0})$.

Thus, very large values characterize
a strong concentration of the structure factor near
$\mathbf{k}=\mathbf{0}$ rather than directly measuring a
thermodynamic correlation length extending far beyond the
simulated lattice.

To display this suppression on a logarithmic scale, we define
\begin{equation}
Q_k=-\log_{10}
\left[
\frac{S_{\mathrm{used}}(\mathbf{k}_x)}
     {S(\mathbf{0})}
\right].
\end{equation}

The base-10 logarithm is used here to express the suppression
of the nonzero-momentum structure factor relative to $S(0)$
in decades; natural logarithms are used in the scaling
expressions. For each of the five independent runs, this quantity was
reconstructed from the stored correlation length using
\begin{equation}
Q_k
=
\log_{10}\left[
1+4\sin^2(\pi/L)\xi_L^2
\right],
\end{equation}
and the resulting values were then averaged.
The $Q_k$ maps in Fig.~\ref{fig:cor_length_maps}(c,d) resolve variations that are less
visible on the linear scale of the $\xi_L/L$ maps. Since the
two quantities are related algebraically, their similar
structures do not constitute independent evidence for ordering.

Both representations retain the numerical limitations of the
original structure-factor calculation, including the
configuration-level intensity floor defined in Eq.~(\ref{eq:S_used}).
In the nearly aligned regime,
$S(\mathbf{0})/N\simeq1$, so saturation at this floor gives
approximately
\[
Q_k\simeq14,
\qquad
\left(\frac{\xi_L}{L}\right)_{\mathrm{cutoff}}
\simeq
\frac{10^7}{2L\sin(\pi/L)}
\simeq1.6\times10^6.
\]
The similar upper limits of the maps at $L=24$ and 96 are
therefore consequences of the cutoff and do not establish
a thermodynamic finite-size trend. The reconstruction of
$Q_k$ cannot recover the original unfloored values.

The black lines in Fig.~\ref{fig:cor_length_maps} mark the contour
$\overline{Q_k}=14-10^{-6}$, where the overbar denotes the
average over five independent runs. This tolerance identifies
the region in which the averaged estimator is nearly saturated
at its cutoff-controlled upper value. It does not define an
exact boundary of numerical reliability: values below this
threshold may also be affected by the imposed floor.

%\begin{figure}[t]
%\centering
%\subfigure{\includegraphics[scale=0.4,clip]{xii-nt-q_T01_alp1_5_L12.eps}\label{fig:xii-nt-q_T01_alp1_5_L12}}\hspace*{-5mm}
%\subfigure{\includegraphics[scale=0.4,clip]{xii-nt-q_T01_alp1_5_L24.eps}\label{fig:xii-nt-q_T01_alp1_5_L24}}\hspace*{-5mm}\\
%\subfigure{\includegraphics[scale=0.4,clip]{xii-nt-q_T01_alp1_5_L48.eps}\label{fig:xii-nt-q_T01_alp1_5_L48}}\hspace*{-5mm}
%\subfigure{\includegraphics[scale=0.4,clip]{xii-nt-q_T01_alp1_5_L72.eps}\label{fig:xii-nt-q_T01_alp1_5_L72}}
%\caption{The maps of the quantity $\log[2\xi_L^2\sin^2(\pi/L)]$ for (a) $L=12$, (b) $L=24$, (c) $L=48$, and (d) $L=72$ as functions of $q$ and $n_t$ at $T=0.1$. The values represent averages from five independent MC runs.}
%\label{fig:corr_length_maps}
%\end{figure}

\subsection{Binder cumulants}

\begin{figure}[t]
\centering
\subfigure{\includegraphics[scale=0.55,clip]{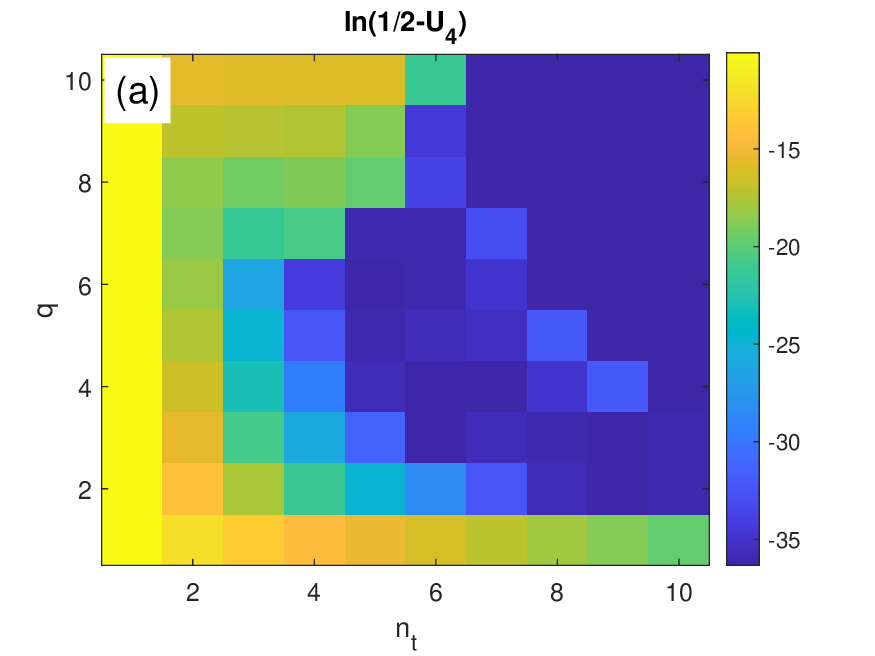}\label{fig:log_u4-nt-q_T01_alp1_5_L96}}\hspace*{-5mm}
\subfigure{\includegraphics[scale=0.55,clip]{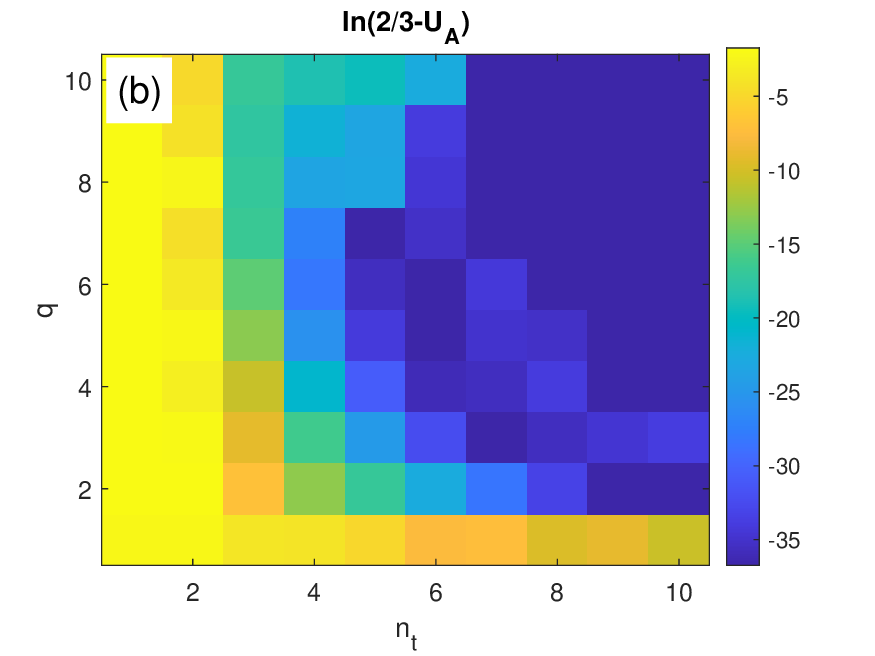}\label{fig:ua-nt-q_T01_alp1_5_L96_new}}
\caption{The maps of (a) the magnetic Binder cumulant $U_4$ and (b) the angular Binder ratio $U_A$ (presented as differences from the respective saturation values on logarithmic scale) as functions of $q$ and $n_t$ at $T=0.1$ for $L=96$.}
\label{fig:bind_cum_maps}
\end{figure}

The Binder quantities provide an additional characterization of the strongly constrained regime. Since both quantities approach well-defined limiting values for a sharply localized order parameter, Fig.~\ref{fig:bind_cum_maps} displays their deviations from these limits on a logarithmic scale. Thus, increasingly negative values correspond to an increasingly close approach to $U_4=1/2$ and $U_A=2/3$, respectively.

The magnetic Binder cumulant shows a pronounced region in which $U_4$ becomes extremely close to $1/2$. The location of this region closely follows the near-zero-$\eta_{\rm eff}$ region in Fig.~\ref{fig:eta_eff_maps} and the large-$\xi_L/L$ region in Fig.~\ref{fig:cor_length_maps}. This behavior is consistent with an increasingly narrow distribution of the magnetization magnitude and therefore with the strong suppression of magnetic-amplitude fluctuations already indicated by the susceptibility.

The angular Binder parameter $U_A$, evolves from values close to $1/2$ at smaller $q$ and $n_t$ toward $2/3$ as these parameters increase. The former value is consistent with a uniformly distributed magnetization angle, for which $\langle A_q^2\rangle=1/2$ and $\langle A_q^4\rangle=3/8$. The approach to $2/3$ indicates a suppression of the relative fluctuations of $A_q^2$, as follows from the identity $U_A=2/3-\operatorname{Var}(A_q^2)/[3\langle A_q^2\rangle^2]$, and is consistent with restricted exploration of the global magnetization orientation during the simulation. 

We note that the logarithmic representation in Fig.~\ref{fig:bind_cum_maps} strongly magnifies small deviations from the limiting Binder values. When these deviations approach floating-point resolution, their magnitudes may be affected by cancellation in the moment-based estimators. Since the complete measurement time series were not retained for all parameter sets, a retrospective evaluation using numerically stable centered variances is unavailable. We therefore interpret the smallest displayed deviations only as indicating that the corresponding Binder parameter is numerically close to its limiting value, without assigning quantitative significance to their detailed magnitudes or residual variation across parameter space.

Since the Hamiltonian depends only on relative spin angles, a uniform rotation of all spins costs no energy, and the unrestricted equilibrium angular distribution of a finite system remains uniform in the absence of symmetry-breaking fields or boundary conditions. Consequently, the observed crossover should be interpreted as a change in angular sampling over the available Monte Carlo time rather than as independent evidence for equilibrium angular locking or true long-range order. Its correspondence with the structures observed in other quantities may reflect the common influence of the rapidly increasing stiffness on both the magnetic fluctuations and the efficiency of local Metropolis sampling.

\subsection{Dependence on relative strength of the higher harmonics}

\begin{figure}[t!]
\centering
\subfigure{\includegraphics[scale=0.4,clip]{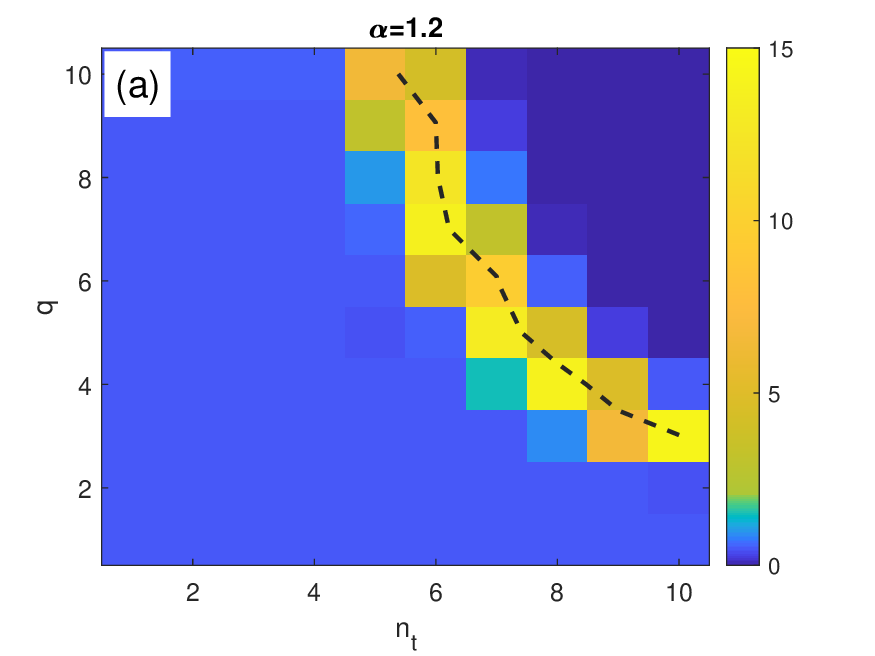}\label{fig:c-nt-q_T01_alp1_2_L48}}\hspace*{-5mm}
\subfigure{\includegraphics[scale=0.4,clip]{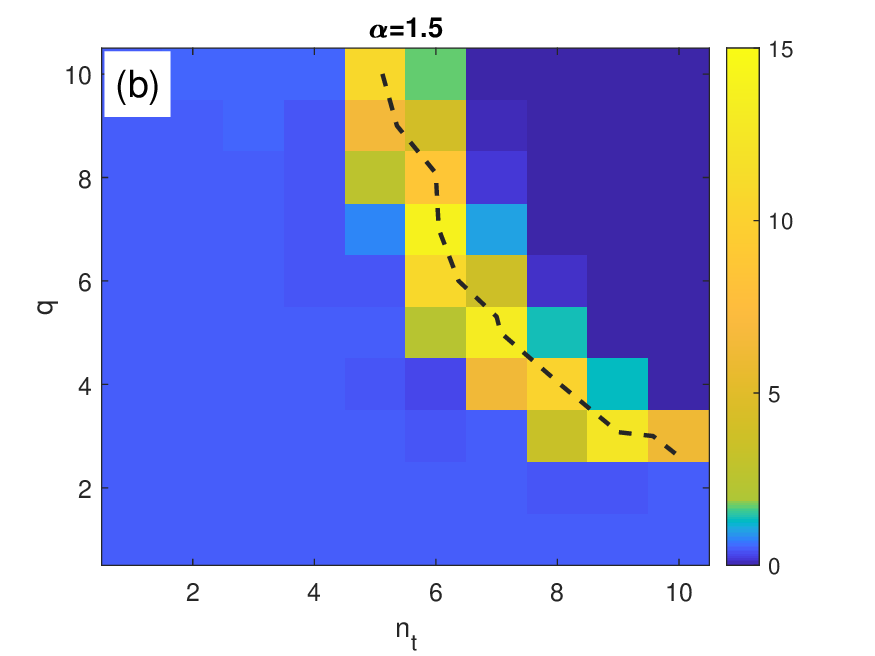}\label{fig:c-nt-q_T01_alp1_5_L48}}\hspace*{-5mm}
\subfigure{\includegraphics[scale=0.4,clip]{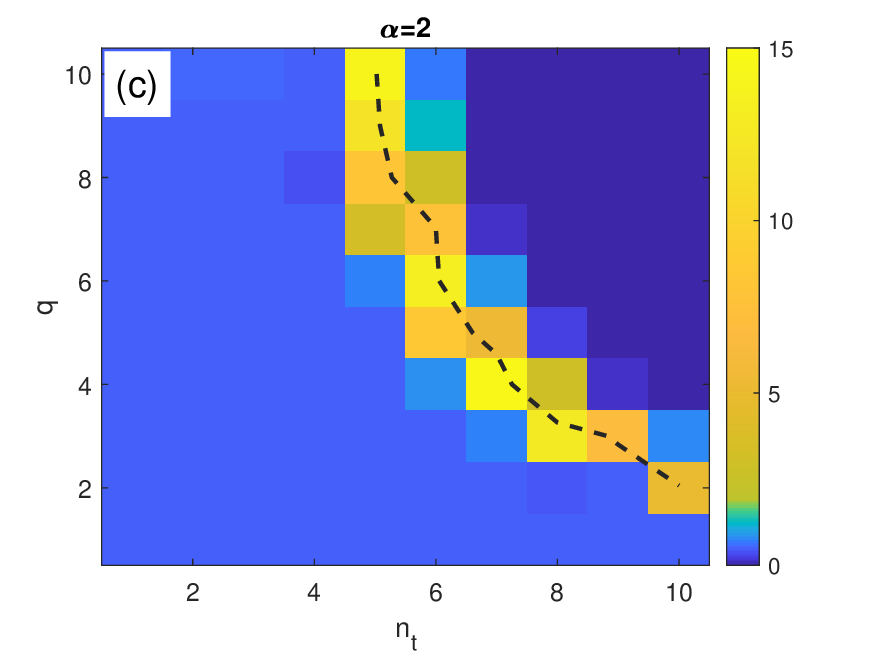}\label{fig:c-nt-q_T01_alp2_L48}}
\caption{Specific heat $c$ at $T=0.1$ in the $(n_t,q)$ parameter plane for (a) $\alpha=1.2$, (b) $\alpha=1.5$, and (c) $\alpha=2$, for $L=48$. The dashed curves indicate the constant bare-stiffness contour $\ln\rho_0=23$, where $\rho_0=\sum_{n=0}^{n_t-1}(\alpha q^2)^n$. As demonstrated in Sec. 5, the approximate coincidence of this contour with the specific-heat ridge for different values of $\alpha$ provides an empirical organization of the finite-run data, rather than evidence for an equilibrium phase boundary.}
\label{fig:c-nt-q_T01_alp}
\end{figure}

%\begin{figure}[t!]
%\centering
%\subfigure{\includegraphics[scale=0.4,clip]{log_rho_0_alp_1_2.eps}\label{fig:log_rho_0_alp_1_2}}\hspace*{-5mm}
%\subfigure{\includegraphics[scale=0.4,clip]{log_rho_0_alp_1_5.eps}\label{fig:log_rho_0_alp_1_5}}\hspace*{-5mm}
%\subfigure{\includegraphics[scale=0.4,clip]{log_rho_0_alp_2.eps}\label{fig:log_rho_0_alp_2}}
%\caption{Stiffness $rho_0$ at $T=0.1$ in the $n_t-q$ parameter plane for (a) $\alpha=1.2$, (b) $\alpha=1.5$, and (c) $\alpha=2$.}
%\label{fig:log_rho_0_alp}
%\end{figure}

So far we have considered $\alpha=1.5$. To determine whether the observed crossover is specifically tied to this choice, Fig.~\ref{fig:c-nt-q_T01_alp} compares the specific-heat maps for $\alpha=1.2$, $1.5$, and $2$. A systematic displacement of the ridge is clearly visible.

Increasing $\alpha$ enhances the relative weight $J_n=\alpha^n$ of the higher-order terms and shifts the strongly constrained regime toward smaller values of $n_t$ and/or $q$. Conversely, for $\alpha=1.2$ a larger number or higher order of harmonics is required to produce a comparable response. Thus, the location of the boundary is continuously tunable by the relative strength of the higher harmonics.

To examine this interpretation more directly, we calculated the bare harmonic stiffness
\begin{equation}
\rho_0 =
\sum_{n=0}^{n_t-1}(\alpha q^2)^n
=
\frac{(\alpha q^2)^{n_t}-1}{\alpha q^2-1}
\end{equation}
throughout the same parameter space. Remarkably, although the position of the specific-heat ridge in the $(n_t,q)$ plane shifts substantially with $\alpha$, the ridge approximately follows a constant-stiffness contour corresponding to $\ln\rho_0 \simeq 23$. The proposal-width tests in Sec.~\ref{MC_problem} show that the position of this ridge depends on the Monte Carlo protocol.

This correspondence suggests that the apparent boundary is not controlled independently by $q$, $n_t$, or $\alpha$. Rather, these microscopic parameters enter primarily through their combined
effect on the local curvature of the interaction potential. In this sense, $\rho_0$ provides a useful effective control parameter for organizing the low-temperature behavior of the model.

The correspondence is only approximate, and we do not imply that $\rho_0$ constitutes a universal scaling variable. The bare stiffness characterizes the quadratic curvature around the ferromagnetically aligned state, whereas the full finite-temperature behavior also involves anharmonic fluctuations, topological excitations, and possible sampling limitations. Nevertheless, the fact that the ridge occurs at approximately the same value of $\ln\rho_0$ for three substantially different values of $\alpha$ is consistent with the rapidly increasing stiffness influencing both the physical fluctuations and the efficiency of sampling. The proposal-width tests in Sec.~5 demonstrate that the ridge position is sensitive to the sampling protocol. Its approximate alignment with a constant-stiffness contour therefore provides an empirical organization of the finite-run data, rather than evidence for an equilibrium phase boundary.

\subsection{Behavior at intermediate temperatures}

\begin{figure}[t!]
\centering
\subfigure{\includegraphics[scale=0.4,clip]{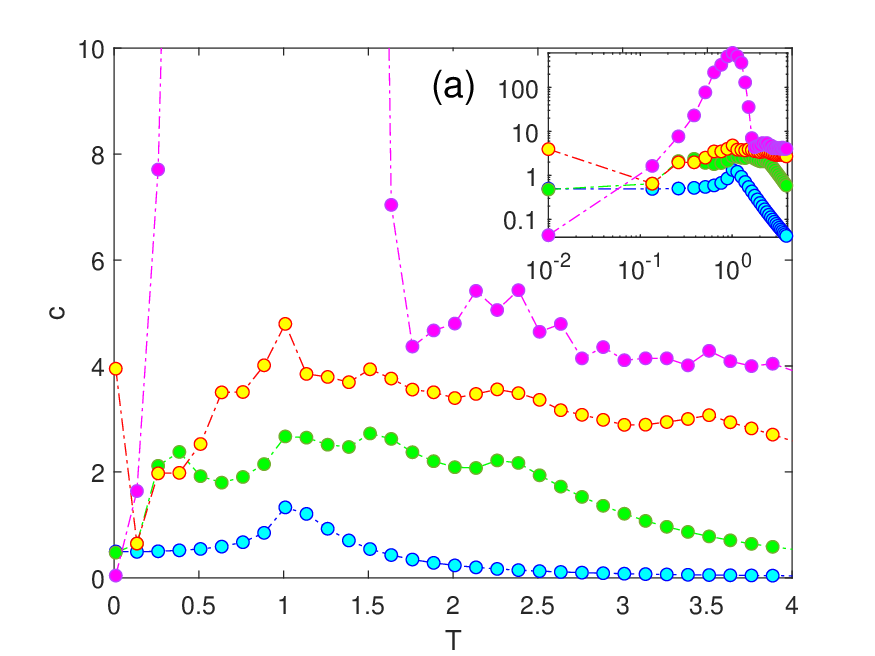}\label{fig:c-T_q_9_alp1_5_L48}}\hspace*{-5mm}
\subfigure{\includegraphics[scale=0.4,clip]{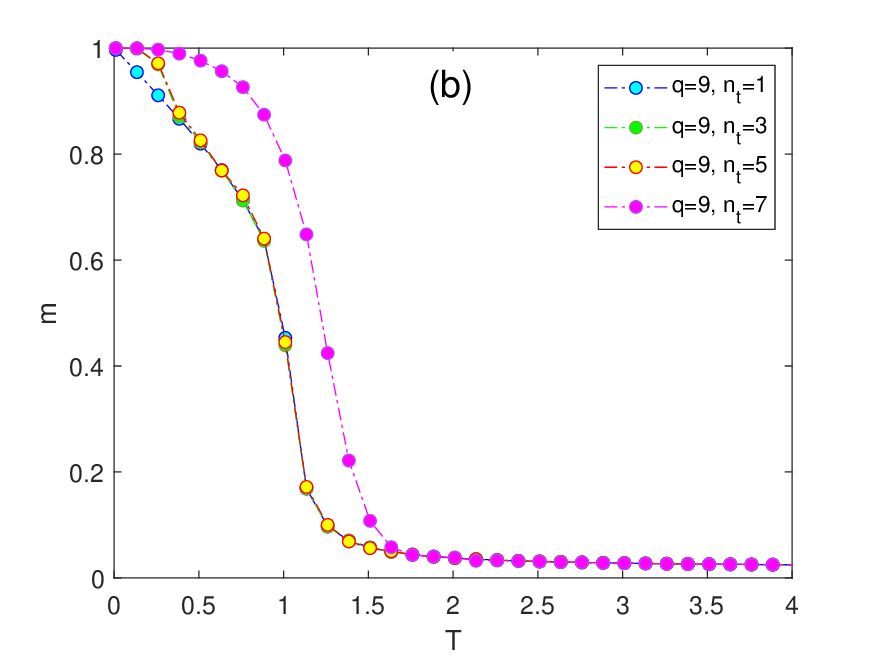}\label{fig:m-nt-q_T01_alp1_5_L48}}\hspace*{-5mm}
\subfigure{\includegraphics[scale=0.4,clip]{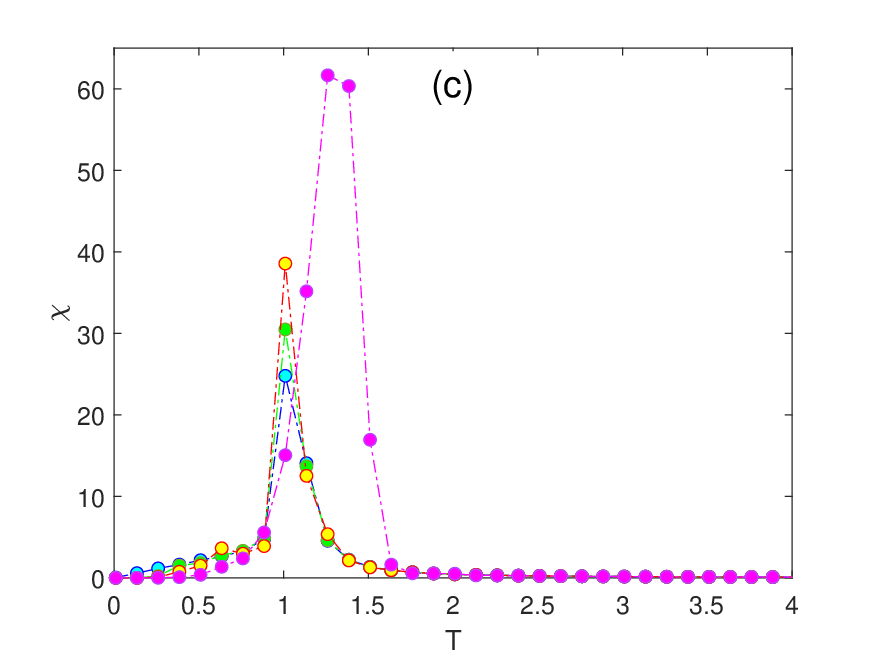}\label{fig:chi-T_q_9_alp1_5_L48}}
\caption{Temperature dependencies of (a) the specific heat (b) the magnetization and (c) the magnetic susceptibility for $q=9$ and selected values of $n_t=1,3,5$ and $7$, and for $L=48$. The log-log plot of the specific heat in the inset of panel (a) better illustrates the behavior on a larger scale and on approach to zero temperature.}
\label{fig:x-T_q9_alp1_5}
\end{figure}

The temperature dependencies in Fig.~\ref{fig:x-T_q9_alp1_5} provide a complementary view of the evolution seen in the fixed-$T$ parameter maps. For $n_t=1$ the model reduces to the conventional XY model, independently of the nominal value of $q$, and the low-temperature specific heat approaches the familiar spin-wave value close to $1/2$. As higher harmonics are introduced, the thermodynamic response becomes progressively more complex.

Most importantly for the present discussion, the low-temperature specific heat becomes strongly suppressed for sufficiently large $n_t$, consistently with the behavior observed in the
$(n_t,q)$ maps at $T=0.1$. At intermediate temperatures, pronounced maxima and broad structures develop, reflecting strong energy fluctuations possibly associated with the higher-harmonic-imposed multiple phase transitions~\cite{zuko25b}.

At the same time, the magnetization remains close to unity over an increasingly broad temperature interval as $n_t$ is increased, while the corresponding susceptibility anomaly shifts toward
higher temperatures. Thus, the suppression of the low-temperature specific heat occurs in the same parameter regime in which the magnetic state appears increasingly rigid and the magnetization
becomes almost insensitive to system size.

The combination of nearly saturated magnetization and strongly suppressed specific heat is particularly noteworthy. Within an ordinary equilibrated harmonic spin-wave picture, increasing the
stiffness suppresses the amplitude of angular fluctuations but does not eliminate their equipartition contribution to the specific heat. The observed tendency $c\rightarrow0$ therefore cannot be attributed to the large stiffness alone.

Taken together, Figs.~\ref{fig:resp_maps}--\ref{fig:x-T_q9_alp1_5} reveal a consistent phenomenology. Upon increasing the number, order, or relative strength of the higher harmonics, the system crosses a relatively narrow region of parameter space beyond which the magnetization becomes nearly size independent, $\eta_{\rm eff}$ becomes extremely small, $\xi_L/L$ grows dramatically, the susceptibility is strongly suppressed, and the magnetic Binder cumulant approaches $U_4=1/2$, consistent with a narrow distribution of the magnetization magnitude, while the angular Binder parameter approaches $U_A=2/3$, consistent with restricted sampling of the global magnetization orientation over the available Monte Carlo time. The systematic displacement of this region with $\alpha$ further associates the effect with the increasing stiffness generated by the higher-harmonic interactions.

These observations define what we refer to below as the \emph{apparently ordered} or \emph{strongly constrained} regime. They do not, however, determine its asymptotic thermodynamic character. In particular, the same rapid increase of stiffness that generates these striking finite-size signatures also leads to severe equilibration problems for local Monte Carlo dynamics. We therefore next examine this numerical limitation before discussing possible physical interpretations of the observed regime.

\section{Monte Carlo equilibration problem}
\label{MC_problem}

A major complication encountered in the present study is the rapidly increasing difficulty of Monte Carlo equilibration. Initially, conventional Metropolis updates with relatively broad angular proposals were employed. At low temperature and large harmonic order, the acceptance probability becomes extremely small because even tiny angular deviations can lead to large changes in the highest harmonic terms. Reducing the proposal interval substantially increases the acceptance rate. However, this introduces a different problem: the Markov chain becomes extremely slow in angular space.

For example, using a characteristic angular step of order $\Delta\phi\sim\frac{2\pi}{10^6}$, the random-walk time required for an individual spin to diffuse through an angular interval of order unity is of order $\tau_{\rm diff}\sim\Delta\phi^{-2}$, which is of order $10^{10}$ attempted updates. Consequently, a very high acceptance rate cannot be interpreted as evidence for ergodicity. The chain may explore only a tiny neighborhood of the initial configuration. This problem was clearly demonstrated by applying the same restricted Metropolis algorithm to the conventional XY model and to the generalized XY models with relatively small $q$ and $n_t$. In these cases the simulations failed to reproduce the expected low-temperature thermodynamic behavior within the available simulation time. In particular, the measured specific heat could become anomalously close to zero. This provides an important warning: numerical values obtained with extremely restricted proposals cannot automatically be interpreted as equilibrium results.

\begin{figure}[t!]
\centering
\subfigure{\includegraphics[scale=0.55,clip]{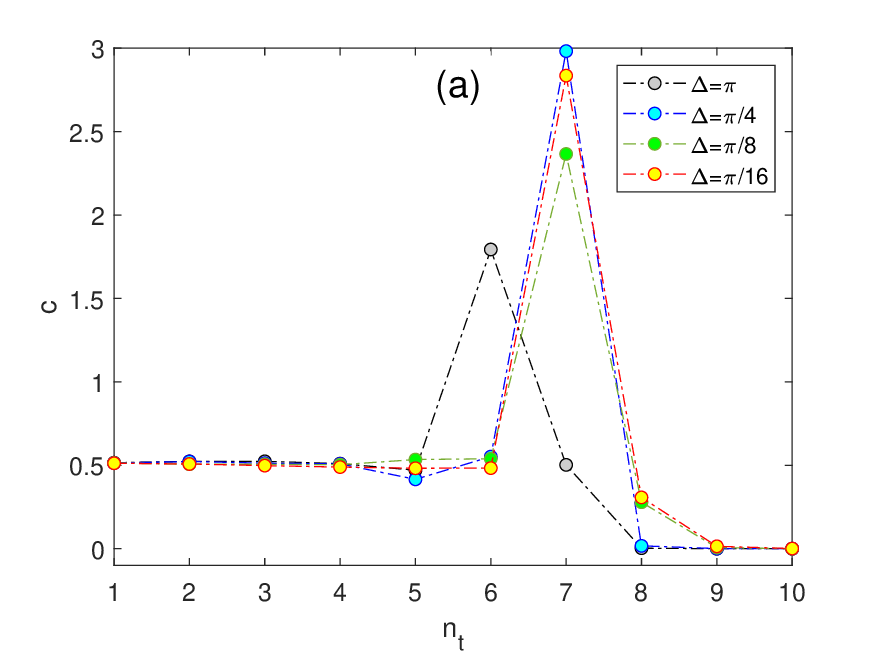}\label{fig:c-nt_delta}}\hspace*{-5mm}
\subfigure{\includegraphics[scale=0.55,clip]{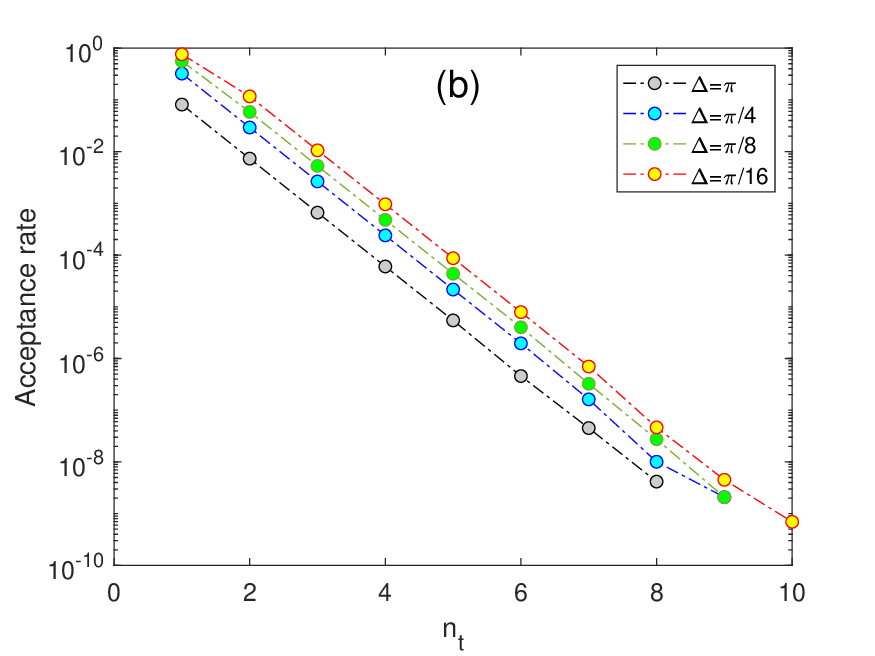}\label{fig:ar-nt_delta}}
\caption{Dependence of (a) the measured specific heat per spin $c$
and (b) the acceptance rate on the number of harmonics $n_t$ for
four Metropolis proposal half-widths $\Delta$, at $L=24$, $T=0.1$,
$q=9$, and $\alpha=1.5$. Trial moves are
$\theta_i'=(\theta_i+\delta)\bmod 2\pi$, with
$\delta$ uniformly distributed on $[-\Delta,\Delta]$.
Each run comprises $10^6$ discarded sweeps followed by
$5\times10^6$ measurement sweeps. The specific-heat maximum occurs
at $n_t=6$ for $\Delta=\pi$ and at $n_t=7$ for the three narrower
proposals. The acceptance rate is displayed on a logarithmic
scale. Lines are guides to the eye.}
\label{fig:proposal_width}
\end{figure}

To examine the dependence of the specific-heat ridge on the proposal
width, we performed additional simulations at $L=24$, $T=0.1$,
$q=9$, and $\alpha=1.5$, using the production schedule of $10^6$
discarded sweeps followed by $5\times10^6$ measurement sweeps.
Trial angular increments were drawn uniformly from
$[-\Delta,\Delta]$. Figure~\ref{fig:proposal_width}(a) shows that
the measured specific heat remains close to the harmonic value
$c\simeq 1/2$ for small $n_t$, whereas the maximum occurs at
$n_t=6$ for $\Delta=\pi$ and at $n_t=7$ for
$\Delta=\pi/4$, $\pi/8$, and $\pi/16$. Further narrowing of the
proposal therefore produces no additional shift resolved on the
integer $n_t$ grid, although the peak heights differ. Thus, the observed shift is confined to the difference between the
broadest proposal and the three narrower proposals.

The acceptance rate decreases approximately exponentially with
$n_t$ over most of the displayed range
[Fig.~\ref{fig:proposal_width}(b)], and narrower proposals generally
give higher acceptance at fixed $n_t$. Nevertheless, higher acceptance
alone does not establish equilibration. The observed shift of the specific-heat maximum with $\Delta$ shows
that its location is sensitive to the proposal scheme on the
simulation time scale used in the production runs. These tests establish this sensitivity
at $L=24$; they do not quantify its magnitude at $L=96$. Consequently,
the ridge in the $L=96$ production map and its approximate
correspondence with a constant-bare-stiffness contour should not
be interpreted as establishing an equilibrium boundary.

\begin{figure}[t!]
\centering
\subfigure{\includegraphics[scale=0.5,clip]{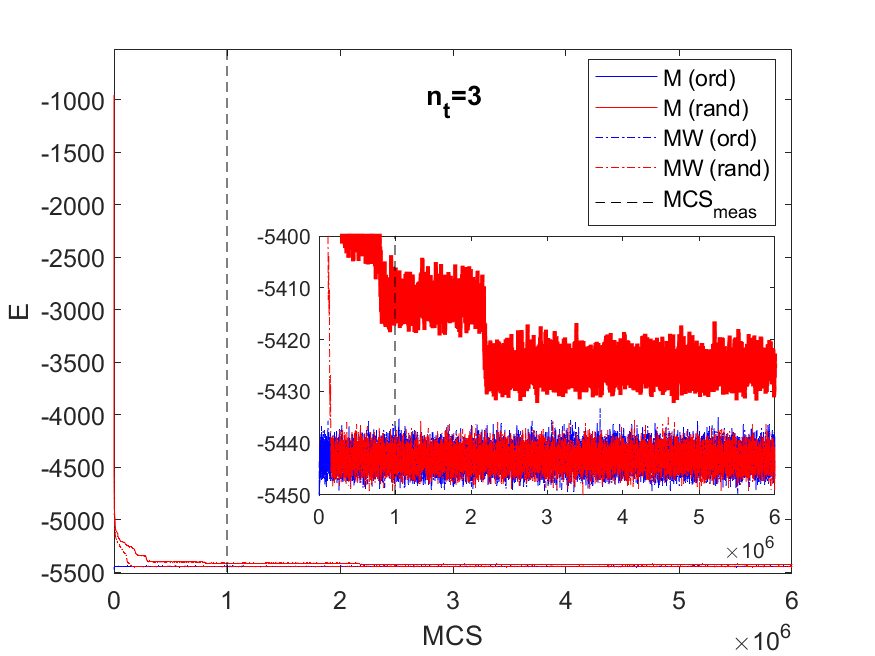}\label{fig:E_ts_rand_vs_ord_q3_full}}\hspace*{-5mm}
\subfigure{\includegraphics[scale=0.5,clip]{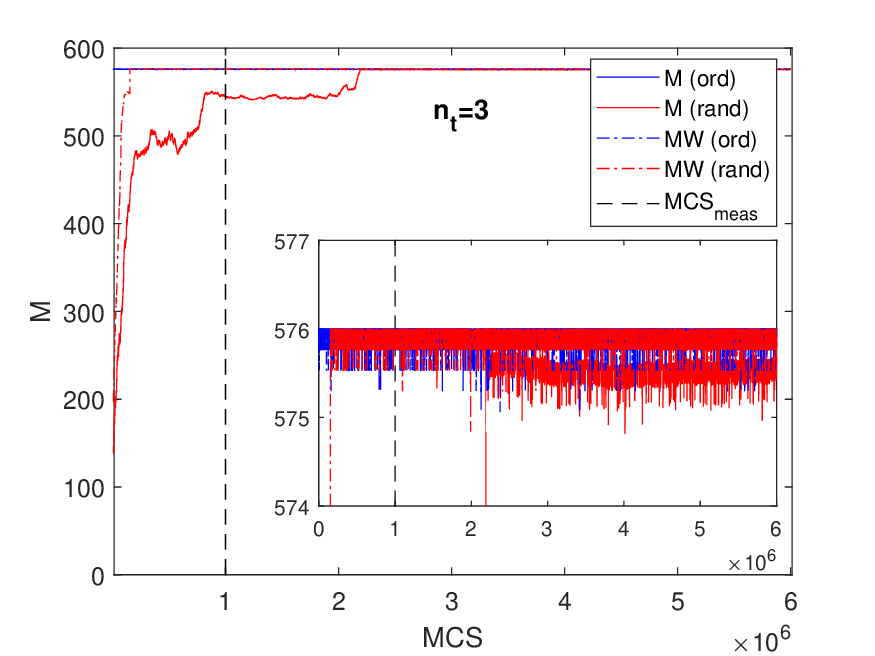}\label{fig:M_ts_rand_vs_ord_q3_full}}\vspace*{-3mm}\\
\subfigure{\includegraphics[scale=0.5,clip]{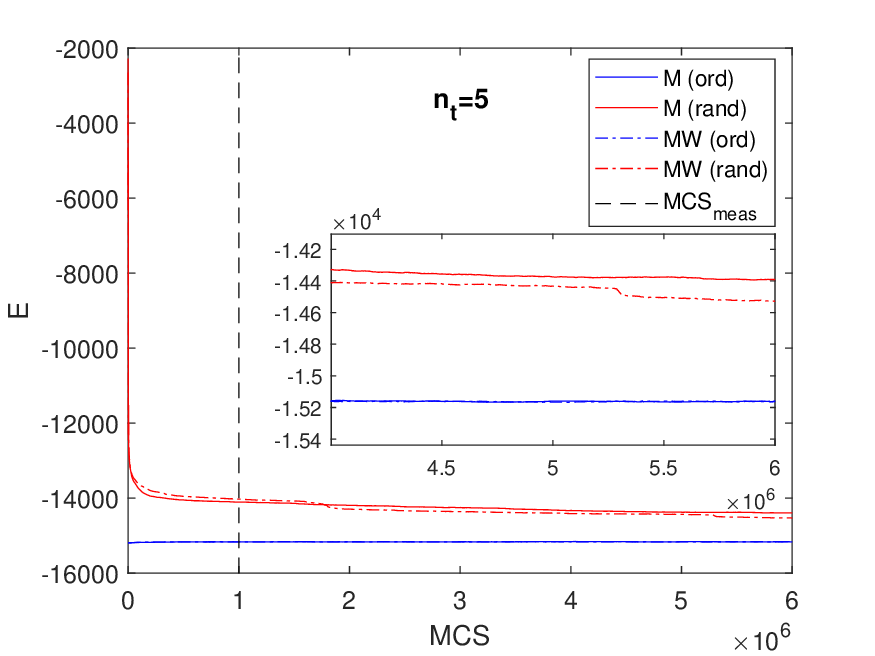}\label{fig:E_ts_rand_vs_ord_q5_full}}\hspace*{-5mm}
\subfigure{\includegraphics[scale=0.5,clip]{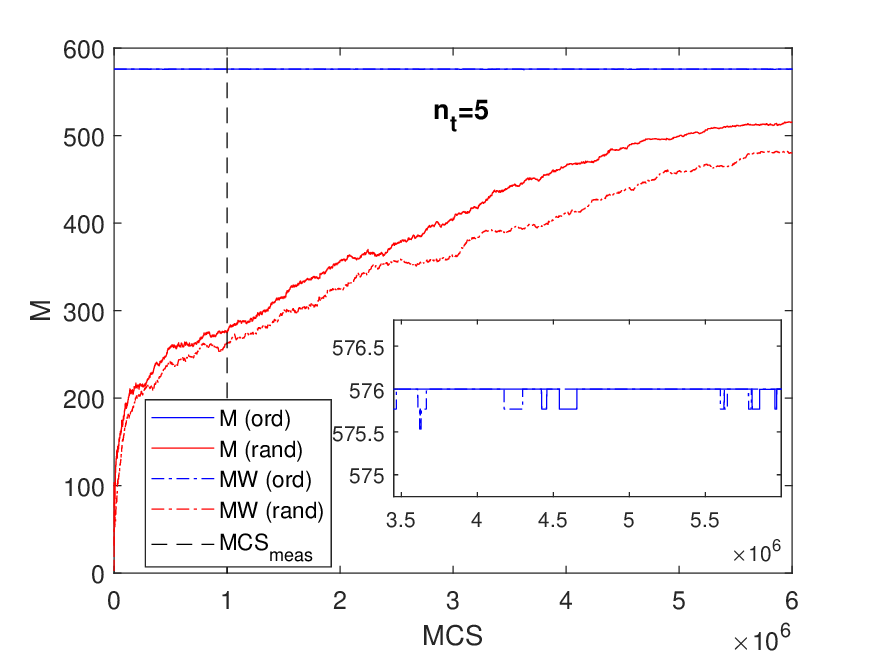}\label{fig:M_ts_rand_vs_ord_q5_full}}\vspace*{-3mm}\\
\subfigure{\includegraphics[scale=0.5,clip]{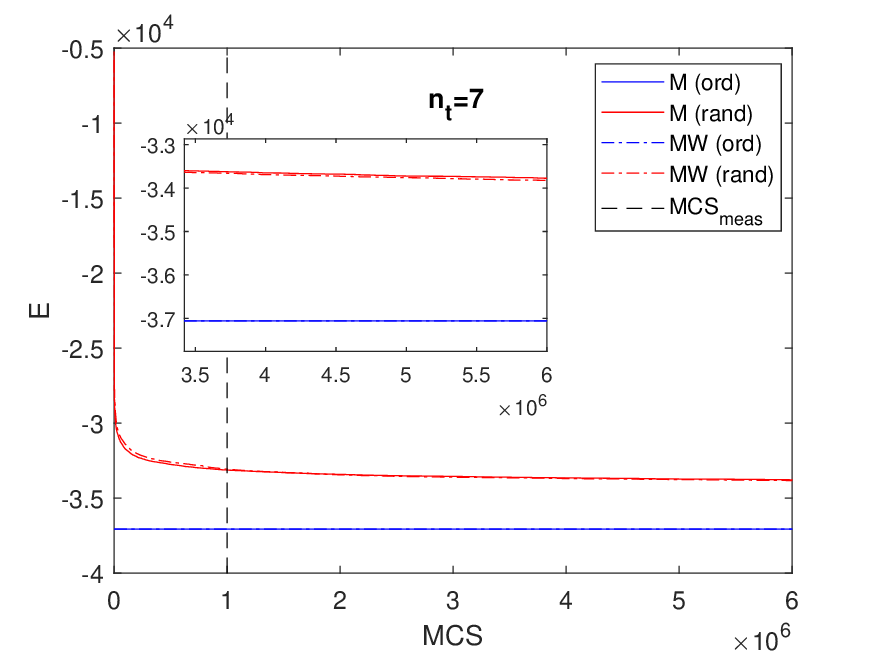}\label{fig:E_ts_rand_vs_ord_q7_full}}\hspace*{-5mm}
\subfigure{\includegraphics[scale=0.5,clip]{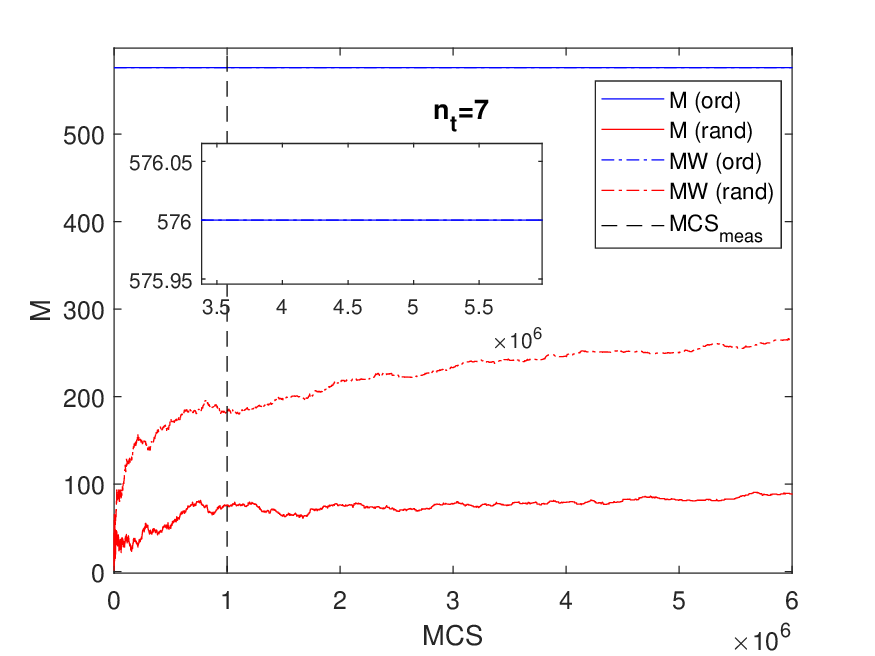}\label{fig:M_ts_rand_vs_ord_q7_full}}
\caption{Energy (left column) and magnetization magnitude (right column)
as functions of update cycles for $L=24$, $T=0.1$, $q=9$,
and $\alpha=1.5$, with $n_t=3$, $5$, and $7$ in the
top, middle, and bottom rows, respectively.
Blue and red curves denote ordered (ord) and random (rand) initial
configurations. Solid curves correspond to Metropolis
updates (M), whereas dash-dotted curves correspond to the
hybrid Metropolis--Wolff scheme (MW).
One update cycle consists of one Metropolis sweep for M
and one Metropolis sweep followed by one Wolff cluster
update for MW; the computational costs per cycle differ.
The vertical dashed lines mark the beginning of the
measurement interval after $10^6$ update cycles.
Insets resolve differences obscured by the main-panel scales.}
\label{fig:initial_states}
\end{figure}

\begin{table}[htbp]
\centering
\small
\caption{
Integrated autocorrelation times of the energy $E$ and
magnetization magnitude $|M|$ for $L=24$, $T=0.1$,
$q=9$, and $\alpha=1.5$.
M and MW denote Metropolis and hybrid Metropolis--Wolff
updates, respectively; ord and rand specify the ordered and random initial
configuration, respectively. Analysis intervals are given in units of
$10^6$ update cycles, while autocorrelation times are
reported in update cycles.
One cycle comprises one Metropolis sweep for M and
one Metropolis sweep followed by one Wolff cluster
update for MW.
A dash denotes an estimate that cannot be obtained reliably;
the reason is indicated in the last column.
}
\label{tab:autocorrelation}
\begin{tabular}{c c c c c c p{5cm}}
\hline
$n_t$ & Update & Initial &
Interval &
$\tau_{\mathrm{int}}(E)$ &
$\tau_{\mathrm{int}}(|M|)$ &
Qualification \\
\hline
3 & M  & ord  & $[0.01,6]$ & 1798 & 562 & Stationary interval \\
3 & M  & rand & $[2.2,6]$ & $5.9\times 10^5$ & $8.5\times 10^4$ & Initialization-dependent plateau with uncertain local estimates\\
3 & MW & ord  & $[0.01,6]$ & 910 & 285 & Stationary interval \\
3 & MW & rand & $[0.2,6]$ & 936 & 262 & Stationary interval \\
\hline
5 & M  & ord  & $[1.5, 6]$ & $2.3 \times 10^5$ & $3.9 \times 10^4$ & Stationary interval with uncertain estimates describing fluctuations within initialization-dependent state \\
5 & M  & rand & $[0, 6]$ & --- & --- & Drift \\
5 & MW & ord  & $[1, 6]$ & $7.4 \times 10^4$ & $2.6 \times 10^4$ & Stationary interval with uncertain estimates describing fluctuations within initialization-dependent state \\
5 & MW & rand & $[0, 6]$ & --- & --- & Drift \\
\hline
7 & M  & ord  & $[0, 6]$ & --- & --- &  Frozen trace \\
7 & M  & rand & $[0, 6]$ & --- & --- & Drift \\
7 & MW & ord  & $[0, 6]$ & --- & --- & Drift \\
7 & MW & rand & $[0, 6]$ & --- & --- & Drift \\
\hline
\end{tabular}
\end{table}

To examine sensitivity to initialization, we compared simulations
started from fully aligned and random spin configurations at
$L=24$, $T=0.1$, $q=9$, and $\alpha=1.5$, for $n_t=3$, 5, and 7.
Each run followed the production schedule of $10^6$ discarded
sweeps and $5\times10^6$ measurement sweeps.
Figure~\ref{fig:initial_states} shows the complete trajectories,
including the initial discarded interval.

With Metropolis updates alone at $n_t=3$, the random-start trajectory undergoes several
relaxation steps and approaches the ordered-start trajectory
on the scale of the main panels. However, the insets reveal
persistent differences in both energy and magnetization.
Following a relaxation event near $2.2\times10^6$ sweeps, the
random-start run reaches an apparently stationary regime with
higher energy and lower magnetization than the ordered-start run.
At $n_t=5$, the random-start magnetization continues to increase
throughout the simulation and remains below the ordered-start
value at its end. For $n_t=7$, the two initializations yield
strongly separated trajectories throughout the run.
Thus, none of the three Metropolis-only comparisons demonstrates
convergence to a common energy and magnetization distribution
within the simulated interval.

The fully aligned state minimizes all bond interactions and
therefore provides a physically motivated low-temperature
initial condition. Failure of relaxation from a random
configuration does not, by itself, establish a bias in the
ordered-start estimates. Nevertheless, apparent stationarity
within an ordered-start trajectory cannot establish equilibration
independent of initialization. In particular, the distinct
late-time plateaus observed at $n_t=3$ illustrate that stationary
appearance alone is insufficient to demonstrate convergence.
The uncertainties obtained from independent ordered-start
production runs quantify their reproducibility but do not
include a possible bias shared by these runs.

To test whether collective updates alleviate the observed
initialization dependence, we supplemented each Metropolis
sweep with one Wolff reflection-cluster update~\cite{wolff89}, using the
full multiharmonic bond potential to construct the clusters.
For the bond potential $V(\vartheta)=-\sum_{n=0}^{n_t-1}J_n\cos(q^n\vartheta)$,
we choose a reflection axis $\phi$ uniformly on $[0,\pi)$
and a seed spin uniformly from the lattice. The reflection is
$R_\phi\theta=(2\phi-\theta)\bmod 2\pi$.
An unassigned neighbor $j$ of a cluster spin $i$ is added with
probability
\[
p_{ij}=1-\exp\!\left[-\frac{\max(0,\Delta V_{ij})}{T}\right],
\qquad
\Delta V_{ij}
=V(R_\phi\theta_i-\theta_j)-V(\theta_i-\theta_j).
\]
All spins in the completed cluster are reflected.

Figure~\ref{fig:initial_states} also compares the resulting energy and magnetization
trajectories (dash-dotted curves) with those obtained using Metropolis updates
alone (solid curves) at $L=24$, $T=0.1$, $q=9$, and $\alpha=1.5$.
For $n_t=3$, the hybrid trajectories initialized from ordered
and random configurations approach a common energy band,
which also agrees with that sampled by the ordered-start
Metropolis run. In contrast, the random-start Metropolis
trajectory remains at a higher energy throughout the
simulation. The collective updates therefore substantially
improve energy relaxation in this case.
For $n_t=5$, the hybrid random-start trajectory reaches
slightly lower energies, but a pronounced separation from
the ordered-start trajectories persists. For $n_t=7$,
the random-start energy relaxation is nearly unchanged
by the addition of Wolff updates. However, the effect of the hybrid updates is observable dependent.
At $n_t=7$, the random-start magnetization increases more
substantially under hybrid updates, despite the small difference
between the energy trajectories. Nevertheless, neither algorithm
reaches the ordered-start magnetization within the simulated interval.

Thus, the tested hybrid scheme improves sampling at
$n_t=3$ but does not eliminate the observed initialization
dependence at larger harmonic counts on the simulated
time scale. Agreement of energy trajectories alone does
not establish equilibration of all observables.

Cluster-size statistics collected over the final
$5\times10^6$ update cycles help explain the limited
effectiveness of the hybrid scheme at larger $n_t$.
For $n_t=3$, the mean Wolff cluster fraction is approximately
$0.9986$ for both initializations, yet the hybrid updates
substantially improve energy relaxation from the random
state. For $n_t=5$, the corresponding fractions are
$0.999993713$ and $0.999988608$ for random and ordered
starts, respectively, while the random-start run at
$n_t=7$ yields $0.999999967$.
Since each partial cluster excludes at least one spin,
$P(|C|<N)\leq N[1-\langle |C|/N\rangle]$.
For $N=576$, the latter three values imply full-lattice
cluster frequencies of at least approximately
$99.638\%$, $99.344\%$, and $99.9981\%$, respectively.
Such global reflections preserve both energy and
magnetization magnitude. Their predominance, together
with the persistent initialization dependence, indicates
that the tested hybrid scheme does not overcome the
sampling limitations at $n_t=5$ and $7$ on the simulated
time scale.

Furthermore, we evaluate integrated autocorrelation times of the energy $E$ and magnetization magnitude $|M|$ for $L=24$, $T=0.1$, $q=9$, and $\alpha=1.5$ for both the Metropolis and hybrid Metropolis--Wolff updates using different initial states (see Table~\ref{tab:autocorrelation}). We estimate the integrated autocorrelation time in update-cycle units as
\[
\tau_{\mathrm{int}}
=
\frac{1}{2}+\sum_{\ell=1}^{W}\rho(\ell),
\]
where $\rho(\ell)$ is the normalized autocorrelation at a lag $\ell$. The summation window $W$ is selected self-consistently as the smallest positive integer satisfying
\[
W \geq 6\left[\frac{1}{2}+\sum_{\ell=1}^{W}\rho(\ell)\right].
\]
If this condition is not reached, the sum extends to the largest available lag. We calculate autocorrelation times only over intervals that are reasonably stationary. The analysis intervals listed in Table~1 were selected separately for the diagnostic trajectories and need not coincide with the production measurement interval. Autocorrelation times obtained within initialization-dependent plateaus characterize fluctuations within the sampled state and do not measure the time required to escape it. Stationarity and finite autocorrelation estimates therefore do not, by themselves, establish global equilibration.

\subsection{Energy fluctuations versus global equilibration}

The behavior of the specific heat provides a particularly useful diagnostic of the equilibration problem. In the production data, $c$ approaches the conventional harmonic value $1/2$ for
relatively small $q$ and $n_t$, whereas it becomes strongly suppressed in the large-$q$, large-$n_t$ regime. This suppression is itself a warning sign because, for any finite harmonic
stiffness, an equilibrated quadratic spin-wave system should retain the equipartition value
\begin{equation}
c\simeq\frac{N-1}{2N}.
\end{equation}

Additional tests with extremely restricted Metropolis proposals illustrate a complementary problem. By choosing sufficiently small angular steps it is possible, in some parameter regimes,
to recover local energy fluctuations corresponding approximately to $c\simeq1/2$, while the magnetization and other global quantities remain essentially unchanged over the entire run. Thus, obtaining the harmonic value of the specific heat is not in itself sufficient evidence for global equilibration.

The two observations together emphasize that local energy fluctuations and long-wavelength angular modes can equilibrate on vastly different time scales. With proposals that are too large, the system may remain almost completely frozen and the measured energy variance is suppressed, giving an anomalously small specific heat. With extremely small proposals, local harmonic fluctuations may be sampled while global angular rearrangements remain prohibitively slow. Neither limit provides a reliable equilibrium description of the strongly constrained region.

\section{Possible physical scenarios}

The obtained diagnostics substantially constrain the
interpretation of the apparent ordering. They support a
distinction between the equilibrium finite-size consequences
of a very large stiffness and the effects of incomplete
sampling and numerical resolution. These effects can coexist:
a system may have an extremely small equilibrium exponent
while its fluctuations are also poorly sampled.
For any fixed finite number of harmonics, the Hamiltonian
remains smooth, short ranged, and globally $O(2)$ symmetric.
Consequently, spontaneous magnetic long-range order at
nonzero temperature is excluded by the Mermin--Wagner
theorem. The unresolved question is therefore how much of
the measured finite-size behavior reflects equilibrium
physics and how much reflects limitations of the numerical
procedure.

\subsection{Extremely stiff quasi-long-range order}

The leading physical interpretation is conventional
low-temperature quasi-long-range order with a very small
positive exponent. Within the spin-wave description,
\begin{equation}
m(L)\propto L^{-\eta/2},
\qquad
\eta\simeq\frac{T}{2\pi\rho_{\mathrm{eff}}},
\end{equation}
where $\rho_{\mathrm{eff}}$ denotes the effective stiffness.
The comparison with
$\eta_{\mathrm{SW}}^{(0)}=T/(2\pi\rho_0)$ shows that the
numerically resolved effective exponents broadly follow
the bare spin-wave prediction. The additional
helicity-modulus measurements for $n_t=2$ yield
$\Upsilon/\rho_0\simeq0.983$--$0.990$, indicating only a
small stiffness renormalization in this scan.
The corresponding correction to the predicted exponent
is approximately $1.0$--$1.7\%$ and does not systematically
remove the residual differences from the magnetization
scaling estimates.

At $\rho_0\sim10^{10}$ and $T=0.1$, the bare spin-wave
exponent is of order $10^{-12}$. The relative change in
magnetization upon doubling the size is then
\begin{equation}
1-\frac{m(2L)}{m(L)}
=1-2^{-\eta/2}
\simeq\frac{\eta}{2}\ln 2,
\end{equation}
which is far below the statistical resolution of the
present simulations. Nearly size-independent magnetization
is therefore compatible with ordinary algebraic scaling,
without requiring a distinct ordered phase.
More generally, observing a prescribed fractional decrease
$\delta$ would require a size ratio
$L_2/L_1=(1-\delta)^{-2/\eta}$, which becomes enormous
as $\eta$ decreases. This observational scale need not
represent a separate physical crossover length: the
algebraic law itself can appear effectively constant over
all accessible sizes.

The resolved-data comparisons support this explanation,
but they do not establish equilibrium throughout the
large-$q$, large-$n_t$ region.

\subsection{Relative-angle constraints and incomplete sampling}

The higher harmonics produce narrow minima and a complex
barrier structure in the relative-angle interaction.
These constraints can strongly impede relaxation, but
they do not select an absolute spin direction.
In particular, a clock-like structure in relative angles
does not convert the finite-harmonic Hamiltonian into a
discrete-symmetry model or remove its continuous
long-wavelength angular mode. It therefore does not
provide an alternative route to finite-temperature
magnetic long-range order.

The numerical tests demonstrate that sampling limitations
contribute substantially to the observed phenomenology.
The specific-heat maximum changes position with the
Metropolis proposal width, while ordered- and random-start
trajectories remain separated for several tested parameter
sets. The correspondence between the ridge and a contour
of constant bare stiffness therefore cannot by itself
identify an equilibrium boundary: increasing stiffness
also suppresses the acceptance and relaxation of local
updates.

Adding Wolff cluster updates improves energy relaxation
at $n_t=3$, but does not remove the observed initialization
dependence at $n_t=5$ and $7$ on the simulated time scale.
The cluster statistics show that almost all updates in
the latter cases reflect the entire lattice during the
measurement interval. Such reflections change the global
orientation but preserve both energy and magnetization
magnitude, limiting their ability to relax these observables.

Numerical saturation imposes a further restriction.
Correlation-length estimates controlled by the imposed
Fourier-intensity floor, and susceptibility or exponent
estimates classified as unresolved, cannot be used as
evidence of an equilibrium ordered state. Taken together,
these findings prevent the sharp structures in the
parameter maps from being assigned an unambiguous
equilibrium interpretation.

\subsection{The singular infinite-harmonic limit}

The limit $n_t\rightarrow\infty$ remains a separate
theoretical question. For the present choice
$J_n=\alpha^n$ with $\alpha>1$, both
$\sum_n J_n$ and the bare stiffness
$\rho_0=\sum_n J_nq^{2n}$ diverge.
Thus, the unnormalized infinite series does not directly
define an ordinary finite-energy bond potential.
Any investigation of this limit must specify the
normalization or limiting prescription, the temperature
scale, and the order in which the thermodynamic and
infinite-harmonic limits are taken.

Different prescriptions may lead to different limiting
models, whose regularity and symmetry constraints must
be assessed separately. The present finite-harmonic
simulations neither establish such a limiting model nor
provide evidence for an associated ordering mechanism.
Accordingly, this possibility is retained as a theoretical
direction rather than an interpretation required by the
observed apparent ordering.

\section{Further sampling strategies and equilibrium diagnostics}

The additional tests identify the main remaining challenge
as reliable sampling of relative-angle configurations and
long-wavelength fluctuations in the extremely stiff regime.
Reducing the Metropolis proposal width improves acceptance,
but acceptance alone does not establish efficient relaxation.
Similarly, the tested Metropolis--Wolff scheme improves energy
relaxation for $n_t=3$, while persistent initialization
dependence and predominantly full-lattice clusters limit
its effectiveness at larger harmonic counts.
Further algorithmic developments should therefore be
assessed through convergence from different initial states
and decorrelation of energy, magnetization magnitude, and
long-wavelength observables, rather than through acceptance
rates or global angular motion alone.

One possible direction is tempering in the interaction
parameters as well as in temperature. Our preliminary
temperature replica-exchange tests became increasingly
expensive in the parameter regime considered here.
Replicas with weakened or fewer higher-order interactions
could provide configurations with less restrictive
relative-angle constraints, while exchanges with the target
model would permit sampling of its equilibrium distribution.
Such a scheme would require adequate overlap between
neighboring replicas and demonstrable round trips through
the parameter ladder. Gradually introducing the higher
harmonics may also provide useful initial configurations,
but an annealing schedule alone would not establish
equilibration.

Another possibility is to update collective angular modes
using Hamiltonian Monte Carlo or proposals constructed
from the harmonic approximation. For any finite harmonic
hierarchy, the interaction is smooth, allowing forces to
be evaluated analytically. A suitable preconditioner could
reduce the separation of relaxation scales between
different Fourier modes. However, the narrow interaction
minima and barriers between competing relative-angle
configurations remain potential obstacles. Any improvement
must therefore be demonstrated for the relevant observables
and parameter ranges; efficient exploration within a single
minimum need not imply efficient sampling between minima.

The immediate priority is to establish reliable equilibrium
estimates at selected parameter points before extending
the simulations to larger lattices. Energy and magnetization
trajectories should be examined for drift and initialization
dependence, with autocorrelation estimates restricted to
sufficiently stationary intervals. Comparisons between
algorithms should also account for their different
computational costs, for example through effective sample
counts per unit wall time. Agreement between independent
runs is necessary evidence of reproducibility, but cannot
exclude a sampling bias shared by those runs.

Once these requirements are met, the total helicity-modulus
measurements presented here for $n_t=2$ can be extended to
larger harmonic counts and lattice sizes. Comparing
$T/(2\pi\Upsilon)$ with the exponent obtained from
magnetization scaling would then test whether the
stiffness-based description remains quantitatively valid
beyond the currently examined regime. Direct measurements
of the correlation function,
\begin{equation}
G(r)\sim r^{-\eta},
\end{equation}
and of the lowest nonzero-momentum structure factors would
provide complementary information. Nevertheless, when
$\eta$ is extremely small, a correlation plateau or nearly
size-independent magnetization can persist over all
accessible distances even in equilibrium. Increasing the
lattice size alone may therefore be insufficient to resolve
the decay.

Future measurements should retain the time series and
unclipped Fourier intensities needed to assess statistical
and numerical resolution. Stable accumulation of fluctuation
estimators can reduce cancellation errors, while explicit
reporting of unresolved values prevents numerical floors
from being interpreted as physical saturation. These
improvements would clarify how far the spin-wave
description can be verified numerically and which features
of the apparent crossover persist under demonstrably
equilibrated sampling.

\section{Discussion}

The presented results identify two intertwined effects of
the harmonic hierarchy. First, the rapidly increasing
stiffness makes the equilibrium magnetization size dependence
exceptionally weak. Second, the narrow relative-angle minima
impede numerical relaxation, so that the observed finite-run
behavior can depart from equilibrium. The comparison with
the bare spin-wave exponent supports the first effect in
the numerically resolved regime. The total helicity-modulus
measurements for $n_t=2$ further show that the stiffness
differs only modestly from its bare value. The resulting
correction to the predicted exponent is approximately
$1.0$--$1.7\%$, although it does not systematically remove
the residual discrepancies in the magnetization scaling
estimates. Thus, the resolved data support the quantitative
relevance of the spin-wave description without establishing
equilibration throughout the parameter plane.

The additional sampling tests demonstrate the importance
of the second effect. The specific-heat maximum depends
on the proposal width, and trajectories initialized from
ordered and random states remain separated for several
tested parameter sets. Consequently, the correspondence
between the observed ridge and a contour of constant
bare stiffness cannot independently identify an equilibrium
boundary. Stiffness controls both the physical fluctuation
amplitudes and the acceptance and relaxation of local
updates. The observed sharp crossover therefore combines
physical finite-size behavior with sensitivity to the
simulation protocol, whose contributions cannot yet be
separated throughout the strongly constrained region.

The hybrid Metropolis--Wolff tests provide a useful
qualification. Collective updates improve energy relaxation
at $n_t=3$, but do not remove the observed initialization
dependence at $n_t=5$ and $7$ on the simulated time scale.
The predominance of full-lattice reflections during the
measurement interval at these larger harmonic counts
helps explain their limited effect: such updates change
the global orientation while preserving energy and
magnetization magnitude. This illustrates why rapid
angular motion need not imply efficient relaxation of
the observables used to diagnose apparent ordering.
Likewise, agreement between independent ordered-start
runs or apparently stationary local fluctuations cannot
by itself establish equilibration of all relevant modes.
Autocorrelation estimates obtained within a trapped
plateau characterize the fluctuations sampled there,
rather than the time needed to escape that state.

Numerical resolution must also be distinguished from
physical suppression of fluctuations. When the
nonzero-momentum Fourier intensity is controlled by
the imposed floor, the large second-moment
correlation-length estimator reflects that cutoff.
Similarly, susceptibility and effective-exponent
estimates classified as unresolved cannot establish
vanishing equilibrium fluctuations or a zero exponent.
The apparent consistency of several observables
therefore does not constitute independent evidence
for an ordered phase when they share sampling or
numerical limitations. In particular, $Q_k$ and
$\xi_L/L$ are algebraically related diagnostics of
the same structure-factor ratio.

For every fixed finite harmonic hierarchy, spontaneous
magnetic long-range order at nonzero temperature is
excluded by the global continuous symmetry and the
smooth, short-range interaction. Extremely stiff
quasi-long-range order provides a natural explanation
for nearly constant magnetization over accessible sizes,
without requiring a distinct ordered phase or a separate
physical crossover length. Such weak algebraic decay
could likewise produce apparently ordered behavior in
a finite experimental sample if comparable stiffness
were realized. This finite-size interpretation should,
however, be distinguished from the incomplete sampling
observed in the simulations.

A complementary perspective is provided by the study
of Hu et al.~\cite{{hu26}}, who investigated the interaction
$V_p(\Delta\theta)=2[(1-\cos\Delta\theta)/2]^p$ and
reported restoration of Gaussian long-wavelength
elasticity and quasi-long-range order under coarse
graining despite the absence of a conventional
microscopic quadratic minimum for $p\neq1$.
Their findings emphasize that strong local angular
confinement, or singular bare curvature, does not
by itself imply magnetic long-range order. In the
present model, every finite harmonic hierarchy retains
a quadratic minimum, but its rapidly increasing
curvature makes algebraic decay difficult to resolve
over finite distances. This comparison reinforces
the need to extend the stiffness measurements beyond
the two-harmonic scan and to establish reliable sampling
of long-wavelength fluctuations in the more strongly
constrained regime. The interactions have different
harmonic spectra and energy landscapes, however,
so their detailed phase behavior need not coincide.

Finally, the infinite-harmonic limit should be treated
separately from the finite models studied numerically.
With $J_n=\alpha^n$ and $\alpha>1$, both the sum of the
couplings and the bare stiffness diverge as
$n_t\rightarrow\infty$. A limiting model therefore
requires an explicit normalization or limiting
prescription, including the temperature scale and
the order of limits. The present results do not
establish an ordering mechanism in that limit.
The outstanding numerical issue for the finite
hierarchy is instead how far the stiffness-based
equilibrium description extends into the region
where sampling and precision limitations dominate.

\section{Conclusions and outlook}

We have investigated the low-temperature behavior of a
two-dimensional XY model with a geometric hierarchy of
harmonic interactions. Increasing the harmonic orders
and their number produces nearly size-independent
magnetization and sharp structures in several finite-size
observables. Comparisons with spin-wave theory show that
the resolved effective exponents broadly follow the
prediction based on the bare stiffness. Additional
total helicity-modulus measurements for $n_t=2$ reveal
only a modest stiffness renormalization, supporting the
interpretation of apparent finite-size order in terms
of an extremely stiff quasi-long-range-ordered regime.

The sampling and precision diagnostics substantially
restrict the interpretation of the remaining parameter
region. The specific-heat maximum depends on the
Metropolis proposal width, ordered- and random-start
trajectories retain different values, and some fluctuation
estimators become numerically unresolved or controlled
by an imposed cutoff. Wolff updates improve energy
relaxation for $n_t=3$, but the tested hybrid scheme
does not eliminate initialization dependence at
$n_t=5$ and $7$, where clusters overwhelmingly span
the entire lattice. The observed ridge therefore cannot
be identified as an equilibrium phase boundary on the
basis of the present data.

For every fixed finite harmonic hierarchy, the model
retains global continuous symmetry and does not support
spontaneous magnetic long-range order at nonzero
temperature. The contribution of the present study is
to characterize how extreme stiffness, finite system
sizes, and restricted sampling combine to produce
apparent ordering, and to identify diagnostics that
prevent these effects from being mistaken for a distinct
ordered phase. Further progress requires validated
equilibrium sampling at selected strongly constrained
parameter points, followed by broader stiffness and
finite-size analyses. The infinite-harmonic limit remains
a separate theoretical problem requiring an explicit
definition of the limiting model.

\section*{Acknowledgment}
This work was supported by the Slovak Research and Development Agency under the Contract no. APVV-24-0091 and the Scientific Grant Agency of Ministry of Education of Slovak Republic under the Contract no. 1/0695/23.

%\bibliography{references}

\begin{thebibliography}{30}
\bibitem{merm66} N. D. Mermin and H. Wagner, Phys. Rev. Lett. {\bf 17}, 1133 (1966).
\bibitem{bere71} V. L. Berezinskii, Sov. Phys. JETP {\bf 32}, 493 (1971).
\bibitem{kost73} J. M. Kosterlitz and D. J. Thouless, J. Phys. C {\bf 6}, 1181 (1973); J. M. Kosterlitz, ibid. {\bf 7}, 1046 (1974).
\bibitem{Ryzh26} V. N. Ryzhov, V. V. Brazhkin, E. E. Tareyeva, Y. D. Fomin, and E. N. Tsiok, Physics-Uspekhi {\bf 69}, 501 (2026).
\bibitem{lee85} D. H. Lee and G. Grinstein, Phys. Rev. Lett. {\bf 55}, 541 (1985).
\bibitem{kors85} S. E. Korshunov, JETP Lett. {\bf 41}, 263 (1985).
\bibitem{carme87} H.-O. Carmesin, Phys. Lett. A {\bf 125}, 294 (1987).
\bibitem{carp89} D. B. Carpenter and J. T. Chalker, Journal of Physics: Condensed Matter {\bf 1}, 4907 (1989).
\bibitem{hlub08} R. Hlubina, Phys. Rev. B {\bf 77}, 094503 (2008).
\bibitem{geng09} J. Geng and J. V. Selinger, Phys. Rev. E {\bf 80}, 011707 (2009).
\bibitem{shi11} Y. Shi, A. Lamacraft, and P. Fendley, Phys. Rev. Lett. {\bf 107}, 240601 (2011).
\bibitem{hubs13} D. M. H\"{u}bscher and S. Wessel, Phys. Rev. E {\bf 87}, 062112 (2013).
\bibitem{qi13} K. Qi, M. H. Qin, X. T. Jia, and J.-M. Liu, J. Magn. Magn. Mater. {\bf 340}, 127-130 (2013).
\bibitem{nui18} D. X. Nui, L. Tuan, N. D. T. Kien, P. T. Huy, H. T. Dang, and D. X. Viet, Phys. Rev. B {\bf 98}, 144421 (2018).
\bibitem{zuko18} M. \v{Z}ukovi\v{c}, Phys. Lett. A {\bf 382}, 2618 (2018).
\bibitem{samlod24} A. Samlodia, V. Longia, R. G. Jha, and A. Joseph, Phys. Rev. D {\bf 110}, 034504 (2024).


\bibitem{doma84} E. Domany, M. Schick, and R. H. Swendsen, Phys. Rev. Lett. {\bf 52}, 1535 (1984).
\bibitem{himb84} J. E. Van Himbergen, Phys. Rev. Lett. {\bf 53}, 5 (1984).
%\bibitem{blot02} H. W. J. Bl\"{o}te, W. Guo, and H. J. Hilhorst, Phys. Rev. Lett. {\bf 88}, 047203 (2002).
\bibitem{ente02} A. C. D. van Enter and S. B. Shlosman, Phys. Rev. Lett. {\bf 89}, 285702 (2002).
\bibitem{ente05} A. C. D. van Enter and S. B. Shlosman, Comm. Math. Phys. {\bf 255}, 21 (2005).
\bibitem{sinh10a} S. Sinha and S. K. Roy, Phys. Rev. E {\bf 81}, 022102 (2010).
\bibitem{sinh10b} S. Sinha and S. K. Roy, Phys. Rev. E {\bf 81}, 041120 (2010).
\bibitem{zuko17} M. \v{Z}ukovi\v{c} and G. Kalagov, Phys. Rev. E {\bf 96}, 022158 (2017).
\bibitem{zuko25a} M. \v{Z}ukovi\v{c}, Phys. Lett. A {\bf 552}, 130627 (2025).

%\bibitem{grason08} G. M. Grason, Europhysics Letters {\bf 83}, 58003 (2008).
%\bibitem{bonnes12} L. Bonnes and S. Wessel, Phys. Rev. B {\bf 85}, 094513 (2012).
%\bibitem{bhas12} M. J. Bhaseen, S. Ejima, F. H. L. Essler, H. Fehske, M. Hohenadler, and B. D. Simons, Phys. Rev. A {\bf 85}, 033636 (2012).
%\bibitem{forg16} L. de Forges de Parny, A. Rancon, and T. Roscilde, Phys. Rev. A {\bf 93}, 023639 (2016).
%\bibitem{frad75} E. H. Fradkin and T. P. Eggarter, Phys. Rev. A {\bf 14}, 495 (1975).
%\bibitem{cairns16} A. B. Cairns,	M. J. Cliffe, J. A. M. Paddison,	D. Daisenberger, M. G. Tucker,	F.-X. Coudert,	and A. L. Goodwin, Nature Chemistry {\bf 8}, 442 (2016).
%\bibitem{zuko16} M. \v{Z}ukovi\v{c}, Phys. Rev. B {\bf 94}, 014438 (2016).
\bibitem{pode11} F. C. Poderoso, J. J. Arenzon, and Y. Levin, Phys. Rev. Lett. {\bf 106}, 067202 (2011).
\bibitem{cano14} G. A. Canova, Y. Levin, and J. J. Arenzon, Phys. Rev. E {\bf 89}, 012126 (2014).
\bibitem{cano16} G. A. Canova, Y. Levin, and J. J. Arenzon, Phys. Rev. E {\bf 94}, 032140 (2016).
\bibitem{nui23} D. X. Nui, N. H. Cuong, N. D. Tung, P. T. Huy, P. N. A. Huy, N. D. T. Kien, and D. X. Viet, Phys. Lett. A {\bf 484}, 129084 (2023).
\bibitem{zuko24} M. \v{Z}ukovi\v{c}, Entropy {\bf 26}, 893 (2024).
\bibitem{zuko25b} M. \v{Z}ukovi\v{c}, Phys. Rev. E {\bf 112}, 044139 (2025).
\bibitem{willsch2024} D. Willsch et al., Nature Physics {\bf 20}, 815–821 (2024).
\bibitem{zhang2024} P. Zhang et al., SciPost Phys. {\bf 16}, 030 (2024).
%\bibitem{ferr88} A. M. Ferrenberg and R. H. Swendsen, Phys. Rev. Lett. {\bf 61}, 2635 (1988).
%\bibitem{ferr89} A. M. Ferrenberg and R. H. Swendsen, Phys. Rev. Lett. {\bf 63}, 1195 (1989).
%\bibitem{wolf04} U. Wolff, Computer Physics Communications {\bf 156}, 143  (2004).
%\bibitem{jose77} J. V. Jos\'{e}, L. P. Kadanoff, S. Kirkpatrick, and D. R. Nelson, Phys. Rev. B {\bf 16}, 1217 (1977).
%\bibitem{elit79} S. Elitzur, R. B. Pearson, and J. Shigemitsu, Phys. Rev. D {\bf 19}, 3698 (1979).
%\bibitem{lapi06} C. M. Lapilli, P. Pfeifer, and C. Wexler, Phys. Rev. Lett. {\bf 96}, 140603 (2006).
%\bibitem{baek13} S. K. Baek, H. M\"{a}kel\"{a}, P. Minnhagen, and B. J. Kim, Phys. Rev. E {\bf 88}, 012125 (2013).
\bibitem{zuko26} M. \v{Z}ukovi\v{c}, IEEE Trans. Magn. {\bf 62}, 1000104 (2026).
\bibitem{wolff89} U. Wolff, Phys. Rev. Lett. {\bf 62}, 361 (1989). 
\bibitem{hu26} S. Hu, X. Pan, K. Chen, Y. Jiang, and Y. Deng,	Persistence of BKT phase transition in the 2D nonanalytic XY model, (2026) arXiv:2609.12560 [cond-mat.stat-mech].

\end{thebibliography}

\end{document}